\documentclass[pdflatex,sn-mathphys-ay]{sn-jnl}

\usepackage{graphicx}%
\usepackage{multirow}%
\usepackage{amsmath,amssymb,amsfonts}%
\usepackage{amsthm}%
\usepackage{bbm}
\usepackage[title]{appendix}%
\usepackage{xcolor}%
\usepackage{textcomp}%
\usepackage{manyfoot}%
\usepackage{booktabs}%
\usepackage{algorithm}%
\usepackage{algorithmicx}%
\usepackage{algpseudocode}%
\usepackage{listings}%
\usepackage{bookmark}
\usepackage{soul}
\usepackage{comment}
\usepackage{siunitx}

\DeclareFontFamily{U}{bbm}{}
\DeclareFontShape{U}{bbm}{m}{n}{<-> bbm10}{}

\newcommand{\Q}{{\widetilde{Q}}}
\newcommand{\p}{{\widetilde{p}}}
\newcommand{\q}{{\widetilde{q}}}
\renewcommand{\d}{{\rm d}}

\newcommand{\E}{{\mathbb E}}
\newcommand{\e}{{\mathrm{e}}}

\newcommand{\dd}{\textup{d}}

\begin{document}

\title[Modeling cellular transport as a non-conservative directed search process with stochastic resetting]{Modeling cellular transport as a non-conservative directed search process with stochastic resetting}

\author*[1]{\fnm{Jos\'e} \sur{Giral-Barajas}}\email{j.giral-barajas24@imperial.ac.uk}
\equalcont{These authors contributed equally to this work.}

\author[1]{\fnm{Samantha} \sur{Linn}}\email{s.linn@imperial.ac.uk}
\equalcont{These authors contributed equally to this work.}

\author[1]{\fnm{Paul C.} \sur{Bressloff}}\email{p.bressloff@imperial.ac.uk}

\affil[1]{\orgdiv{Department of Mathematics}, \orgname{Imperial College London}, \orgaddress{\city{London}, \postcode{SW7 2AZ}, \country{UK}}}

\abstract{There is growing interest in non-conservative stochastic search processes in which searchers are continuously introduced to and removed from a search domain. One characteristic feature of non-conservative search is that its stationary target arrivals follow a homogeneous Poisson process with intensity equal to the stationary target flux. Here we model certain types of cellular transport as non-conservative directed search (NCDS) with stochastic resetting. Examples include cytoneme-mediated morphogen transport during embryonic development and motor-driven vesicle transport to synaptic targets in neuronal axons and dendrites. We develop the theory using ballistic transport along a pair of branches radiating from a common node, with a target at the distal end of one branch and the other branch taken to be semi-infinite. Searchers are inserted into the node at rate $\lambda$, degraded at rate $\mu$, and reset to the node at rate $r$ possibly with resetting delays. We calculate the stationary target inter-arrival statistics in terms of the first-passage time density of single-particle search. Comparing NCDS to sequential search-and-capture (SSAC), wherein a single particle resets upon finding the target and searches anew, we show how mean NCDS inter-arrival times remain finite in the limit $r\rightarrow 0$ even though those of SSAC blow up. We also characterize the parameter regimes in which NCDS outpaces SSAC. Finally, we use NCDS to model cytoneme-mediated transport and find that its predictions agree with experimental data. Altogether our results underscore the substantial influence of particle non-conservation on target search times with stochastic resetting.}

\maketitle
\section{Introduction}\label{sec:intro}
\begin{figure}[b!]
    \centering
        \includegraphics[width=0.5484\textwidth]{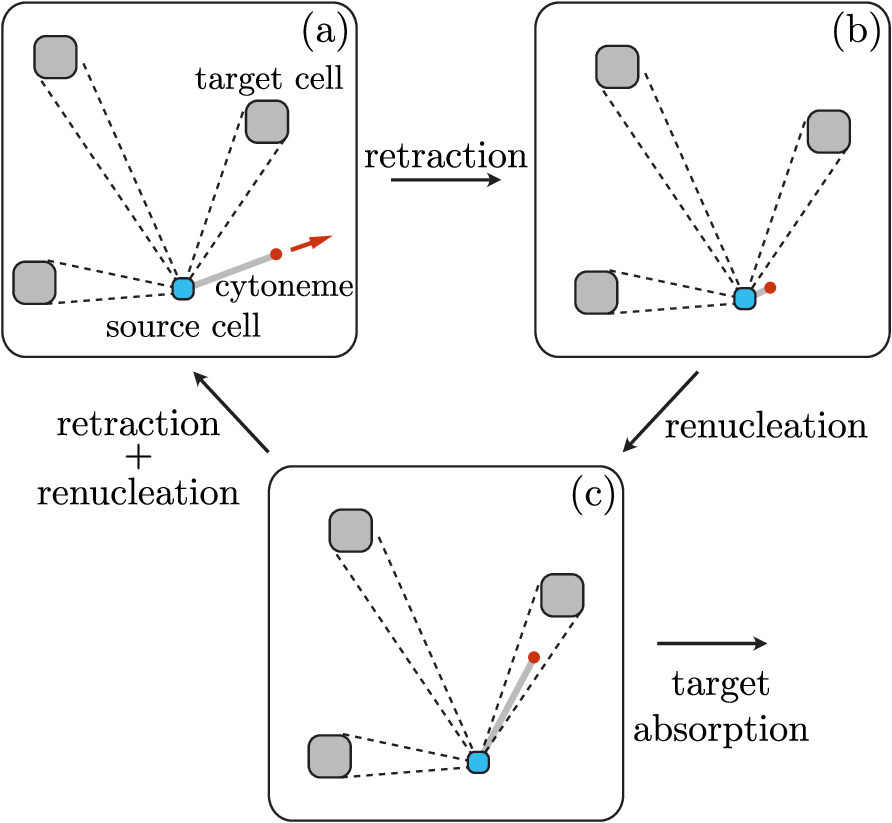}
    \caption{Schematic illustration of cytoneme-mediated directed search with resetting. (a) A cytoneme nucleates from a source cell and grows at a constant speed in a direction not in the shadow of a target cell. (b) The cytoneme retracts back to the source cell. (c) The cytoneme renucleates in a direction that is now towards a target cell. Either the cytoneme reaches the target and delivers its morphogen or retracts and the process repeats}
    \label{fig1}
\end{figure}

There are a number of search processes in cell biology that are strongly directed in the sense that the searcher spends most of its time moving ballistically in a single direction, possibly interspersed with static periods \citep{Bressloff13}. Two canonical examples are the motor-driven intracellular transport of vesicles to synaptic targets in the axons and dendrites of neurons \citep{Rook00,Dynes07,Brown13,Maeder14a}, and the transport of morphogen at the tips of growing actin-rich filaments (cytonemes) to target cells during development \citep{Sanders13, Kornberg14, Stanganello16, Othmer25}. A schematic illustration of the latter is presented in Fig.~\ref{fig1}, which depicts an individual cytoneme nucleating from a source cell and growing in a particular direction that may or may not be towards a surrounding target cell. If the cytoneme fails to find a target after some random time, it retracts back to the source cell after which it can renucleate and grow in a different direction. Assuming the new direction is randomly distributed, the probability of being directed towards a particular target depends on the angle subtended with respect to the source cell. At the level of a single cytoneme, we can interpret these stochastic dynamics as a directed search process with stochastic resetting and delays due to finite return and renucleation times \citep{Bressloff20,Bressloff21}. This model therefore builds upon the recent work of \cite{Othmer25} by allowing cytoneme reorientation via retraction and regrowth. It also complements the more familiar examples of bidirectional search processes with resetting, such as Brownian motion studied by \cite{Evans11a,Evans11b,Evans14} and active particles studied by \cite{Evans18}, see the extensive review by \cite{Evans20}.

\begin{figure}[ht!]
    \centering
        \includegraphics[width=0.5484\textwidth]{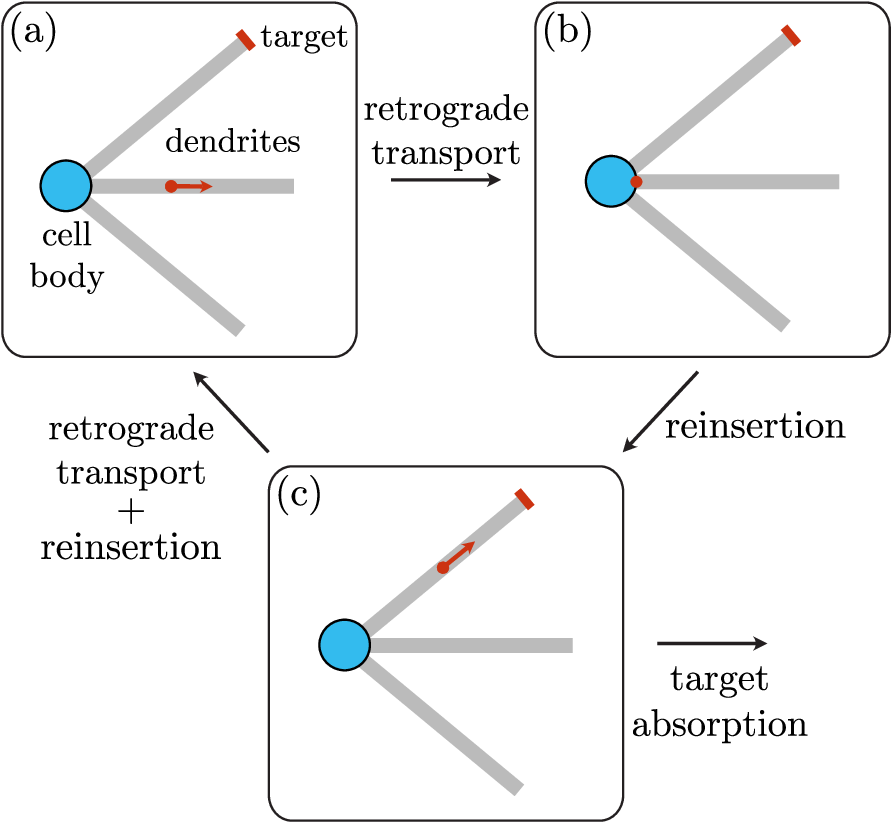}
    \caption{Schematic illustration of motor-based directed search with resetting. (a) A kinesin-driven cargo complex moves in an anterograde direction along a dendrite that does not contain a target. (b) The complex returns to the cell body via dynein-mediated retrograde transport. (c) The complex is reinjected into a dendrite that contains a synaptic target. Either the complex reaches the target and delivers its cargo or switches to retrograde motion}
    \label{fig2}
\end{figure}

An individual motor-driven cargo complex can also realize a form of directed search with resetting, as illustrated in Fig.~\ref{fig2} for the dendritic branches of a neuron. Long-range vesicular transport involves molecular motors actively walking along microtubules, which are polarized polymer filaments with biophysically distinct ($+$) and ($-$) ends. This polarity determines the preferred direction of movement for an individual molecular motor. For example, kinesin motors move towards the $(+)$ end whereas dynein motors move towards the $(-)$ end of a microtubule. One also finds that microtubules of both polarities align axially along neuronal dendrites. Thus the combined action of kinesin and dynein motors, or the switching between microtubules of opposite polarity, allow vesicles to undergo ballistic transport away from or towards the cell body \citep{Hirokawa05,Maday14}. Figure \ref{fig2} shows a motor complex undergoing anterograde motion along a dendrite that may or may not contain a synaptic target. The analog of cytoneme retraction is the return of the complex to the cell body via retrograde motion. Note, however, that in contrast to cytonemes, such returns tend to occur once cargo has been delivered rather than spontaneously.

In our previous work on directed search processes \citep{Bressloff20,Bressloff21}, we assumed that whenever a searcher reaches a target it delivers its cargo (morphogen, synaptic vesicle) before returning to the reset location (source cell, cell body) where it is resupplied with new cargo. Thus each searcher undergoes multiple rounds of sequential search-and-capture (SSAC), resulting in cargo accumulation at the target. The latter clearly depends on the target arrival statistics, which are determined by the first-passage time (FPT) density for a searcher to find the target \citep{Bressloff19,Giral25,Giral26a}. Hence, in general, the inter-arrival time distribution is non-exponential.

A critical assumption of the SSAC model based on Figs.~\ref{fig1} and \ref{fig2} is that whenever a particle returns to its source, either spontaneously or after finding the target, it is subsequently reintroduced into the search domain. This has two major implications. First, spontaneous returns can be modeled in terms of stochastic resetting. Second, particle number is conserved. While physically plausible, the latter implication is not practical in many biological settings as it requires substantial system-level coordination to ensure that only a single searcher is active and, moreover, that it searches sequentially. Herein we eliminate the constraint that the number of searchers is fixed by assuming the following: (i) new particles are continuously introduced into the search domain at a constant rate $\lambda$; (ii) particles are mortal, that is, they degrade at some constant mortality rate $\mu$; (iii) particles are not recycled after delivering their cargo. Hence, each particle permanently departs the search domain either by finding the target, possibly after several rounds of resetting, or by degrading prior to finding the target. We refer to the resulting model as a form of non-conservative directed search (NCDS). In the particular example of cytoneme-based search, assumption (i) arises via the spontaneous nucleation and growth of new cytonemes, whereas assumptions (ii) and (iii) hold when retracting cytonemes are not renucleated.

The theory of non-conservative search processes is considerably less developed than that of search processes with a fixed number of particles. Most work on the \mbox{non-conservative} case has focused on the fastest FPT to a target, after which the search process is terminated \citep{Campos24, Lawley25, Grebenkov25, Meyer25, Linn26, Boyer26, Pal26, Grebenkov26}. One exception is our recent study of the target arrival statistics for a general non-conservative search process \citep{Giral26b}. Exploiting a natural mapping between non-conservative stochastic search and queueing theory, we derived the full time-dependent distribution of target arrivals under minimal assumptions on the underlying search process. In particular, we established that the stationary inter-arrival time distribution is exactly exponential, regardless of the details of the search process. This universality implies that the target arrival statistics of a non-conservative search process are much simpler than those of SSAC processes involving a fixed number of particles.

\begin{figure}[t!]
    \centering
        \includegraphics[width=0.68\textwidth]{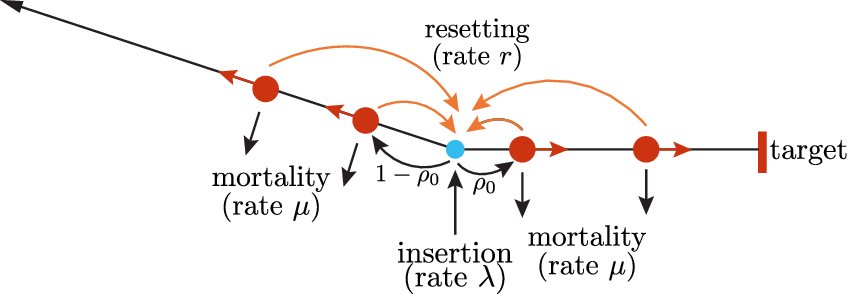}
    \caption{1D domain $\Omega =(-\infty,0)\cup \{0\}\cup (0,L]$ for NCDS. A finite branch of length $L$ and a semi-infinite branch are joined at a single common node (small blue circle). The target is located at the distal end of the finite branch. New particles are inserted into the node at rate $\lambda$ and enter either the right-hand branch with probability $\rho_0$ or the left-hand branch with probability $1-\rho_0$. Each particle moves at constant speed $v$ away from the node and resets back to the node at rate $r$ until it either dies at rate $\mu$ or finds the target and delivers a resource}
    \label{fig3}
\end{figure}

In this paper we use the general mathematical framework introduced by \cite{Giral26b} to analyze the target arrival statistics in a 1D model of NCDS. We consider a simplified version of Figs.~\ref{fig1} and \ref{fig2} consisting of a finite branch and a semi-infinite branch joined at a single common node, with a target at the end of the finite branch (see Fig.~\ref{fig3}). New particles are inserted into the node at a constant rate $\lambda$ and enter either the right-hand branch with probability $\rho_0$ or the left-hand branch with probability $1-\rho_0$. The particles move at constant speed $v$ along either branch, reset to the node at rate $r$, and are permanently removed at rate $\mu$. However, particles in the right-hand branch may find the target and deliver their cargo prior to removal. Note that Fig.~\ref{fig3} could represent cytonemes nucleating from a source cell that are restricted to grow in only two directions, one of which is towards a target cell. However minimal, this model can easily be generalized to involve additional branches or to have continuous nucleation directionality; one simply needs to modify the probability $\rho_0$ accordingly.

Our main goal is to determine the statistics of target arrival events for the NCDS model and compare them to the well-established arrival statistics of SSAC. While the theory of our model remains general throughout, we illustrate and interpret our results using parameters within the observed ranges for cytoneme-mediated transport in the \emph{Drosophila} wing imaginal disc. In focusing on this specific application, we believe our analysis sheds rigorous light on the utility of cytoneme retraction in accelerating transport.

The structure of the paper is as follows. In section \ref{sec:single-res}, we consider a single-particle version of Fig.~\ref{fig3} without continual insertion and mortality ($\lambda=\mu=0$). This yields a single-particle directed search process with stochastic resetting. We solve the forward Kolmogorov equation for the FPT density in Laplace space and use it to calculate the mean first-passage time (MFPT) to the target. We also extend the analysis to include delays from finite return times and refractory periods. In section \ref{sec:non-conservative}, we determine the target arrival statistics of the full non-conservative process in Fig.~\ref{fig3} for general $\lambda,\mu >0$. We first solve a macroscopic evolution equation for the particle concentration to show that the stationary target flux is $J_L=\lambda \widetilde{f}(\mu)$, where $\widetilde{f}$ is the Laplace transform of the single-particle FPT density with resetting. We then analyze how mortality and delays affect this flux. In section \ref{sec:comparison}, we compare the target arrival statistics of NCDS with those of the analogous conservative SSAC process. We show that target arrivals form an inhomogeneous Poisson process whose time-dependent rate tends to $J_L$, so that arrivals asymptotically approach a homogeneous Poisson process with mean arrival rate $J_L$. We use this to compare the mean inter-arrival times of NCDS and SSAC and to identify parameter regimes in which NCDS outpaces SSAC. We also compute the NCDS and SSAC coefficients of variation to compare their target inter-arrival statistics beyond the mean. In section \ref{sec:cytoneme}, we apply these results to cytoneme-mediated transport in the \emph{Drosophila} wing imaginal disc. We briefly review recent cytoneme models, detail our parameter choices, and systematically explore NCDS observables across realistic parameter ranges. Altogether our results indicate that the more biologically-plausible model of NCDS can yield more frequent and more reliable target arrivals than SSAC, despite the former involving additional stochasticity.

\section{Single-particle directed search with stochastic resetting}\label{sec:single-res}
Consider a single particle moving ballistically on the 1D configuration shown in Fig.~\ref{fig3} with $\lambda=\mu=0$. Let $x\in [0,L]$ denote position on the finite branch with the target at $x=L$, and let $z\in[0,\infty)$ denote position on the semi-infinite branch. The points $x=0$ and $z=0$ are identified as the common node. The particle starts at the node and moves along one of the branches at speed $v$. Since the location of the target is unknown, the particle selects a branch at random.  For the sake of generality, let $\rho_0$ and $1-\rho_0$ be the probability that it selects the right-hand (finite) and left-hand (\mbox{semi-infinite}) branch, respectively. (In the absence of any \emph{a priori} information we would take $\rho_0=1/2$.) In the absence of resetting, it follows that either the particle finds the target after a time $L/v$ with probability $\rho_0$ or never finds it with probability $1-\rho_0$. Consequently, for $\rho_0<1$ the MFPT to find the target is infinite.

\subsection{Instantaneous stochastic resetting}\label{subsec:single-instantaneous}
\begin{figure}[ht!]
    \centering
        \includegraphics[width=10cm]{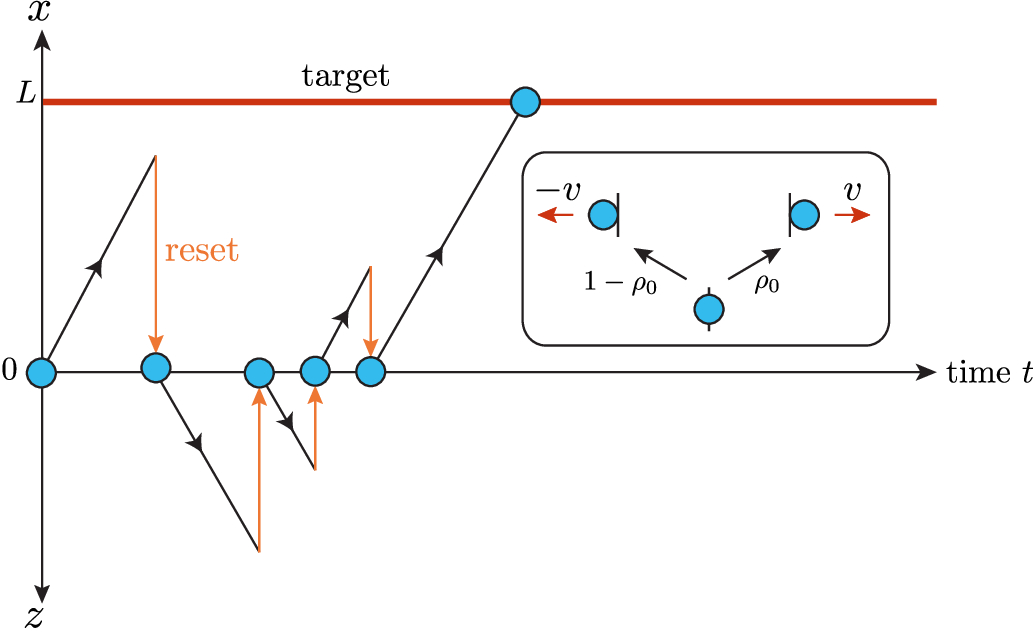}
    \caption{Sample trajectory of single-particle directed search with instantaneous resetting in the \mbox{semi-infinite} domain $\Omega =(-\infty,0)\cup \{0\}\cup (0,L]$ of Fig.~\ref{fig3}. After each reset, the particle moves rightward with probability $\rho_0$ and leftward with probability $1-\rho_0$ (see inset)}
    \label{fig4}
\end{figure}

A well-known mechanism for obtaining a finite MFPT is to introduce a stochastic resetting protocol; see the extensive review by \cite{Evans20}. In the case of the above directed search process, we assume that at a random sequence of times generated by a homogeneous Poisson process with rate $r$ the particle instantaneously resets to the node, after which the directed search process repeats (see Fig.~\ref{fig4}). Let $p_+(x,t)$ denote the probability density that the particle is at position $x\in [0,L]$ of the right-hand branch at time $t$. Similarly, let $p_-(z,t)$ be the corresponding probability density that it is at position $z \in [0,\infty)$ of the left-hand branch. We then have the forward Kolmogorov equation

\begin{subequations} 
  \begin{align}
    \frac{\partial p_+}{\partial t} &= - v \frac{\partial p_+}{\partial x} - r  p_+ +r \rho_0Q(t) \delta(x), \quad x\in [0,L),\label{B1}\\ 
    \frac{\partial p_-}{\partial t} &= -v \frac{\partial p_-}{\partial z} - r p_- +r (1-\rho_0) Q(t)\delta(z),\quad  z\in [0,\infty),\label{B2}
  \end{align}
together with the initial conditions
  \begin{equation}\label{B4}
    p_+(x,0)=\rho_0 \delta(x),\quad p_-(z,0)=(1-\rho_0)\delta(z).
  \end{equation}
\end{subequations}
(We assume throughout that $\lim_{z\rightarrow \infty}p_-(z,t)=0$.) Here $Q(t)$ denotes the survival probability of the particle, that is, the probability that it has not found the target up to time $t$,
\begin{equation}\label{Q}
  Q(t):=\int_0^Lp_+(x,t)\,\dd x+\int_0^{\infty} p_-(z,t)\,\dd z.
\end{equation}
The corresponding FPT probability density is related to the survival probability via
\begin{equation}\label{fQ}
  f(t):=-\frac{\dd Q}{\dd t} = vp_+(L,t).
\end{equation}
The last equality follows from differentiating \eqref{Q} with respect to $t$ and using the forward Kolmogorov equation. This shows that the FPT density can be equated with the probability flux into the target.

Given the survival probability $Q(t)$, the MFPT (if it exists) is
\begin{equation}\label{QT}
  T=\int_0^{\infty}Q(t)\,\dd t=\lim_{s\rightarrow 0}\Q(s).
\end{equation}
We determine $\Q(s)$ and therefore $T$ by solving the forward Kolmogorov equation in Laplace space,
\begin{subequations}
  \begin{align}
    v \frac{\partial \p_+}{\partial x} +(s+ r)  \p_+ &=\rho_0(1+r \Q(s)) \delta(x), \quad x\in [0,L),\label{LTB1}\\ 
    v \frac{\partial \p_-}{\partial z} +(s+ r) \p_- &=(1-\rho_0)(1+r \Q(s)) \delta(z),\quad  z\in [0,\infty).\label{LTB2}
  \end{align}
\end{subequations}
Here $\widetilde{g}(\cdot,s)=\int_0^\infty \e^{-st}g(\cdot,t)\,\textup{d}t$ denotes the Laplace transform of a function $g(\cdot,t)$. For the moment, we assume that $\Q(s)$ is prescribed; we determine it later using the Laplace transform of \eqref{Q}. We can re-interpret the source terms as probability fluxes at the origin such that \eqref{LTB1} and \eqref{LTB2} can be rewritten in the equivalent form
\begin{subequations}
  \begin{align}
    v \frac{\partial \p_+}{\partial x} +(s+ r)  \p_+ &=0, \quad x\in (0,L),\label{LT1}\\ 
    v \frac{\partial \p_-}{\partial z} +(s+ r) \p_- &=0,\quad  z\in [0,\infty),\label{LT2}
  \end{align}
supplemented by the boundary conditions 
\begin{equation}\label{LTBC}
  v\p_+(0,s)=\rho_0(1+r \Q(s)) ,\quad v\p_-(0,s)=(1-\rho_0)(1+r \Q(s)).
\end{equation}
\end{subequations}

Equations \eqref{LT1}--\eqref{LTBC} have the solution
\begin{subequations}
  \begin{align}
    \p_+(x,s)=\rho_0\left [\frac{1+r \Q(s)}{v}\right ]\e^{-(r+s)x/v},\label{p+}\\
    \p_-(z,s)=(1-\rho_0)\left [\frac{1+r \Q(s)}{v}\right ]\e^{-(r+s)z/v}.\label{p-}
  \end{align}
\end{subequations}
Substituting this solution into the Laplace transform of \eqref{Q} and evaluating the integrals then yields the self-consistency condition
\begin{equation}
  \Q(s)=\frac{1+r \Q(s)}{r+s}\left [\rho_0\bigg (1-\e^{-(s+r)L/v}\bigg )+1-\rho_0\right ].
\end{equation}
Rearranging this equation, we find
\begin{equation}\label{LTQsol}
  \Q(s)=\frac{\Lambda(r+s)}{r+s-r \Lambda(r+s)},
\end{equation}
with $\Lambda(r) = 1-\rho_0 \e^{-r L/v}$, which also implies
\begin{equation}\label{fs}
  \widetilde{f}(s) = 1-s\widetilde{Q}(s) = \frac{s+r}{r+s\rho_0^{-1}\e^{(s+r)L/v}}.
\end{equation}

Finally \eqref{QT} implies that the MFPT with instantaneous resetting is
\begin{equation}\label{Tr}
  T\equiv T(r)= \frac{\Lambda(r)}{r-r \Lambda(r)} = \frac{\rho_0^{-1}\e^{rL/v}-1}{r}.
\end{equation}

\begin{figure}[ht!]
    \centering
        \includegraphics[width=0.55\textwidth]{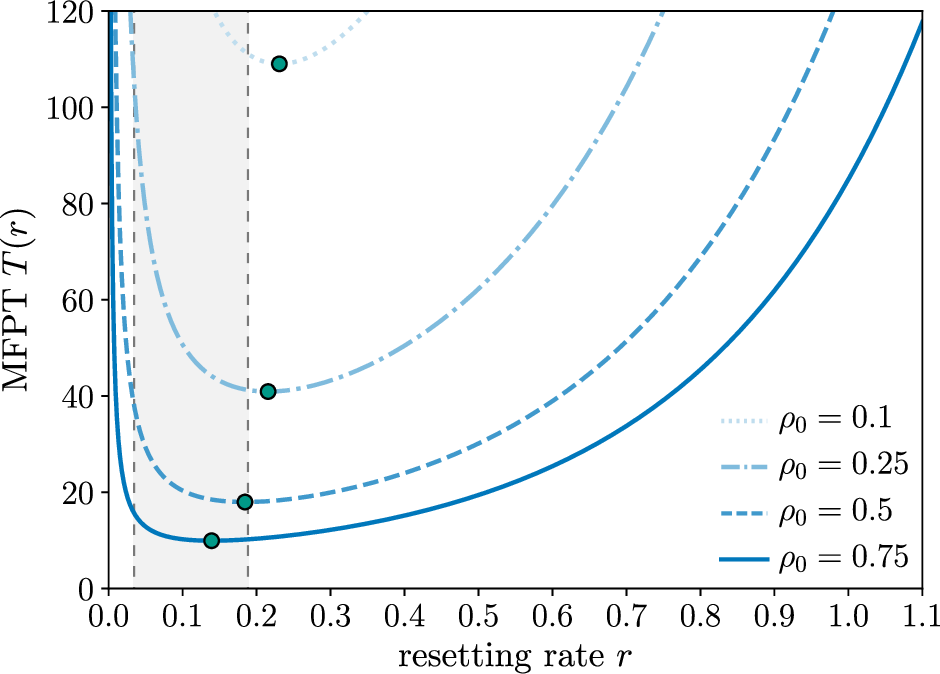}
    \caption{Plots of the MFPT $T(r)$ for directed search with instantaneous resetting \eqref{Tr} as a function of the resetting rate and various $\rho_0$. The green dots represent the MFPT evaluated at the optimal resetting rate \eqref{rstar} for each value of $\rho_0$. The gray shaded area represents the regime of biologically feasible parameters for cytoneme-mediated transport (see section \ref{sec:cytoneme}). We set $L=25$ and $v=6$}
    \label{fig5}
\end{figure}

Taking the $r$-derivative of $T$ and finding its zero yields the `optimal' resetting rate which minimizes the MFPT,
\begin{align} \label{rstar}
    r^* = \frac{v}{L}(1+W_0(-\rho_0/e)),
\end{align}
where $W_0(\cdot)$ denotes the principal branch of the Lambert W function. Example plots of $T$ as a function of the resetting rate $r$ and various probabilities $\rho_0$ are shown in Fig.~\ref{fig5}. We see the characteristic unimodal dependence of the MFPT on $r$, which reflects the fact that $T \rightarrow \infty$ in the limit $r\rightarrow 0$. Moreover, as expected, the curves shift upward as $\rho_0$ decreases, since the probability of being inserted into the right-hand branch containing the target decreases. The optimal resetting rate $r^*$ also shifts to the right as there is greater need to `rescue' a particle that is more often inserted into the left-hand branch.

\subsection{Effects of resetting delays}\label{subsec:single-delays}
\begin{figure}[ht!]
    \centering
        \includegraphics[width=0.591\textwidth]{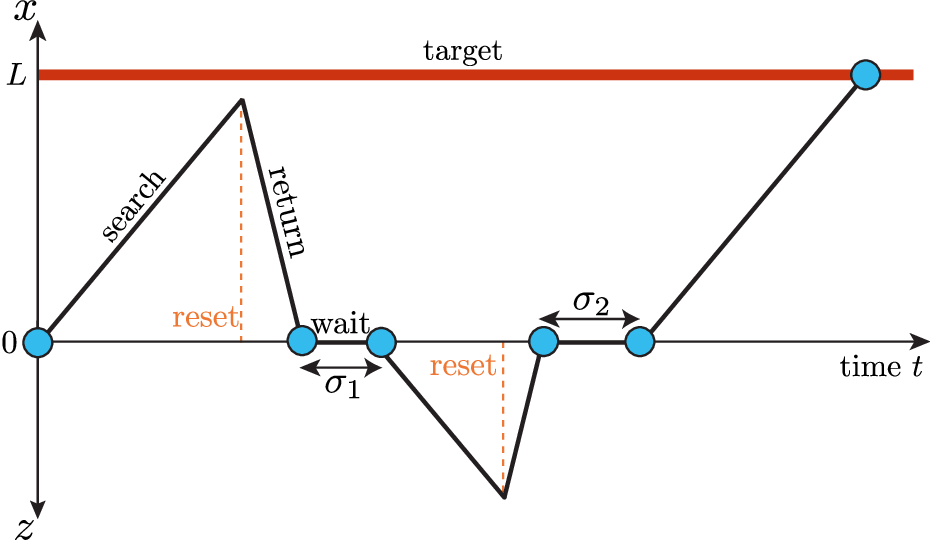}
    \caption{Analog of Fig.~\ref{fig4} for directed search with stochastic resetting and delays due to finite returns at a constant speed $V$ and waiting at the node. The refractory periods $ {\sigma}_1, {\sigma}_2$ are generated by an exponential waiting time density $\psi(\sigma)=\eta \e^{-\eta \sigma}$ with rate $\eta$}
    \label{fig6}
\end{figure}

The unrealistic assumption of instantaneous resetting and restart can be relaxed by including two sources of delays: a refractory period following each reset \citep{Evans19a,Mendez19a} and a finite return time \citep{Pal19a,Mendez19,Pal20,Bodrova20}. We introduce these delays into the directed search model given by \eqref{B1} and \eqref{B2} along lines analogous to those of \cite{Bressloff20}. First, we assume that rather than instantaneously resetting, the particle returns to the common node at finite speed $V$. If $X(\varsigma_n)\in (-\infty,0)\cup (0,L)$ is the position of the particle at the $n$th reset time $\varsigma_n$, then the finite return time is $|X(\varsigma_n)|/V$. Second, we assume that when the particle reaches the node after resetting it remains there for an exponentially distributed waiting time $\sigma_n$ with rate $\eta$. We refer to the latter as the refractory state. We thus have alternating rounds of search, return, and wait, as illustrated in Fig.~\ref{fig6}.

Let $p_+(x,t)$ and $q_+(x,t)$, $x\in [0,L]$, denote the probability densities that the particle is moving along the right-hand branch in the anterograde and retrograde directions, respectively. The corresponding quantities on the left-hand branch are given by $p_-(z,t)$ and $q_-(z,t)$, $z\in [0,\infty)$. Let $P_0(t)$ denote the probability that the particle is in the refractory state at time $t$. The generalized forward Kolmogorov equation takes the form
\begin{subequations}
  \begin{align}
    &\frac{\partial p_+}{\partial t} = - v\frac{\partial p_+}{\partial x} - r  p_+ ,\quad \frac{\partial q_+}{\partial t} = V \frac{\partial q_+}{\partial x} + r p_+ ,\quad x\in (0,L),\label{A1}\\ 
    &\frac{\partial p_-}{\partial t} = -v \frac{\partial p_-}{\partial z} - r p_-,\quad \frac{\partial q_-}{\partial t} = V \frac{\partial q_-}{\partial z} + r p_- ,\quad z\in (0,\infty),\label{A2}\\
    &\frac{\dd P_0}{\dd t}=V [q_+(0,t)+q_-(0,t)]-\eta P_0(t),\label{A3}
  \end{align}
together with the absorbing boundary condition $q_+(L,t)=0$ and sticky boundary conditions
  \begin{equation}\label{A4}
    v p_+(0,t)=\rho_0\eta P_0(t),\quad  v p_-(0,t)=(1-\rho_0)\eta P_0(t),\quad t>0,
  \end{equation}
\end{subequations}
and initial conditions $p_+(x,0)=\rho_0\delta(x)$, $p_-(z,0)=(1-\rho_0)\delta(z)$, $q_+(x,0)=0$, $q_-(z,0)=0$ for $x\in(0,L)$ and $z\in(0,\infty)$, and $P_0(0)=0$.

Equation \eqref{A1} represents the ballistic motion along the right-hand branch in which the particle can irreversibly switch from the anterograde to the retrograde state at the resetting rate $r$. Equation \eqref{A2} describes the analogous motion on the left-hand branch. The first term on the right-hand side of \eqref{A3} is the total retrograde flux into the node, whereas the second term represents the particle leaving the refractory state at a rate $\eta$ and reentering one of the branches. This yields the sticky boundary conditions in \eqref{A4}. Note that in terms of sample paths, the corresponding waiting time density for the refractory period $\sigma$ is the exponential $\psi(\sigma)=\eta \e^{-\eta \sigma}$.

The survival probability now takes the form
\begin{equation}\label{Qdelay}
  Q(t;\eta,V)=\int_0^L[p_+(x,t)+q_+(x,t)]\,\dd x+\int_0^{\infty} [p_-(z,t)+q_-(z,t)]\,\dd z+P_0(t).
\end{equation}
Differentiating both sides of \eqref{Qdelay} with respect to $t$ and using the forward Kolmogorov equation yields
\begin{equation}\label{ref_fpt_dens}
    \frac{\dd Q}{\dd t}=\int_0^L\left [- v\frac{\partial p_+}{\partial x} +V \frac{\partial q_+}{\partial x} \right ]\,\dd x+\int_0^{\infty}\left [- v\frac{\partial p_-}{\partial z} +V \frac{\partial q_-}{\partial z} \right ]\,\dd z +\frac{\dd P_0}{\dd t} = -vp_+(L,t).
\end{equation}
The FPT density is therefore equal to the flux into the target as before.

While the influence of the return and refractory periods on the FPT density is not explicit from the final expression in \eqref{ref_fpt_dens}, solving for the Laplace transform of $p_+(L,t)$ reveals their contributions. Laplace transforming equations \eqref{A1}--\eqref{A4} and using the pre-defined initial conditions gives
\begin{subequations}
  \begin{align}
    & v\frac{\partial \p_+}{\partial x} + (r+s)  \p_+ =0,\quad V \frac{\partial \q_+}{\partial x} -s\q_+=- r \p_+, \quad x\in (0,L),\label{LTA1}\\
    & v \frac{\partial \p_-}{\partial z} + (r+s) \p_-=0,\quad  V \frac{\partial \q_-}{\partial z} -s\q_-=- r \p_-, \quad z\in (0,\infty),\label{LTA2}\\
    & \widetilde{P}_0(s)=\frac{V}{s+\eta}[\q_+(0,s)+\q_-(0,s)],\label{LTA3}
\end{align}
together with the absorbing boundary condition $\q_+(L,s)=0$ and sticky boundary conditions
  \begin{equation}\label{LTA4}
    v \p_+(0,s)=\rho_0 [1+\eta\widetilde{P}_0(s)],\quad v\p_-(0,s)=(1-\rho_0) [1+\eta\widetilde{P}_0(s)].
  \end{equation}
\end{subequations}
The 1 inside the square brackets arises from the Laplace transform of the initial conditions after \eqref{A4}, which injects unit probability flux at the node at $t=0$.

The solution of equations \eqref{LTA1}--\eqref{LTA3} takes the form
\begin{subequations}
  \begin{align}
    \p_+(x,s)&=A_+(s)\e^{-(r+s)x/v},\\
    \q_+(x,s)&=\frac{r}{V}\e^{sx/V}\int_x^L\e^{-sx'/V}\p_+(x',s)dx'\nonumber\\
    &= \frac{r\xi(s)A_+(s)}{V}\left [\e^{-(r+s)x/v}-\e^{-(r+s)L/v}\e^{-s(L-x)/V}\right ], 
  \end{align}
and
  \begin{align}
    \p_-(z,s)& = A_-(s)\e^{-(r+s)z/v},\\ 
    \q_-(z,s)& = \frac{r}{V}\e^{sz/V}\int_z^{\infty}\e^{-sz'/V}\p_-(z',s)dz' = \frac{r\xi(s)A_-(s)}{V} \e^{-(r+s)z/v},
  \end{align}
\end{subequations}
with 
\begin{equation}
  \xi(s)=\frac{1}{(r+s)/v+s/V}.
\end{equation}
The unknowns $A_{\pm}(s)$ are determined using the sticky boundary conditions in \eqref{LTA4}, which yield the pair of equations
\begin{subequations}
  \begin{align}
    vA_+(s)&=\rho_0\left(1+\frac{\eta r}{s+\eta}\xi(s)\left[A_+(s)\left(1-\e^{-L/\xi(s)}\right)+A_-(s)\right]\right),\\
    A_-(s)&=\frac{1-\rho_0}{\rho_0}A_+(s).
  \end{align}
\end{subequations}
After some algebra, we find that
\begin{equation}\label{eq:Aplus}
  A_+(s)=\frac{\rho_0(s+\eta)}{v(s+\eta)-\eta r \xi(s)[1-\rho_0\e^{-L/\xi(s)}]}.
\end{equation}

Given the solution for $A_+(s)$, the Laplace transformed FPT density is
\begin{equation}\label{fs2}
  \widetilde{f}(s;\eta,V)=vA_+(s)\e^{-(r+s)L/v}=\frac{\rho_0(\eta+s)[rV+s(v+V)]\e^{-L(r+s)/v}}{\eta\rho_0 rV\e^{-L\left(\frac{r+s}{v}+\frac{s}{V}\right)}+s[(\eta+s)(v+V)+rV]},
\end{equation}
hence the MFPT with finite return and refractory periods is given by
\begin{equation}\label{TrnV}
    T(r;\eta,V) = -\lim_{s\to 0} \widetilde{f}'(s;\eta,V) = \Big( 1 + \frac{v}{V}+\frac{r}{\eta}\Big)\frac{\rho_0^{-1}\e^{rL/v}-1}{r} - \frac{L}{V}.
\end{equation}
It can be checked that taking the zero-delay limits $V\rightarrow \infty$ and $\eta \rightarrow \infty$ in \eqref{TrnV} recovers the instantaneous resetting MFPT in \eqref{Tr}. 

\begin{figure}[ht!]
    \centering
    \includegraphics[width=\textwidth]{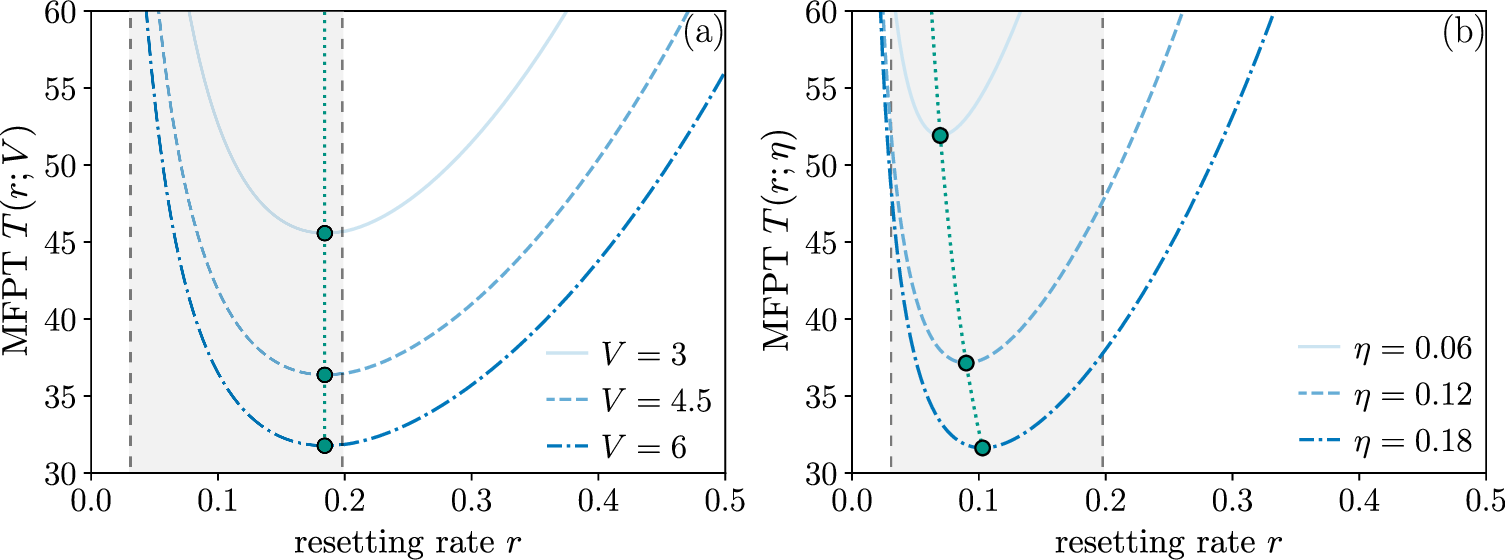}
    \caption{MFPT for directed search with stochastic resetting and various delays. (a) MFPT as a function of the resetting rate $r$ and various return speeds $V$. The green markers represent the MFPT at the optimal resetting rate given by \eqref{rstar}. (b) MFPT as a function of the resetting rate $r$ and various mean refractory periods $\eta^{-1}$. The green markers represent the MFPT at the optimal resetting rate given by the numerical solution of \eqref{eq:rstar_eta_cons}. The gray shaded area represents the regime of biologically feasible parameters for cytoneme-mediated transport (see section \ref{sec:cytoneme}). We set $L\!=\!25$, $v\!=\!6$, and $\rho_0\!=\!0.5$}
    \label{fig7}
\end{figure}

In Fig.~\ref{fig7} we plot the MFPT as in \eqref{TrnV} as a function of the resetting rate with either a finite return speed $V$ or a finite refractory rate $\eta$. The optimal resetting rate $r^*$ is not influenced by the return velocity since more frequent resetting corresponds to faster return periods; see green markers in Fig.~\ref{fig7}a. The optimal resetting rate is therefore given by \eqref{rstar} regardless of the return velocity. In contrast, $r_\eta^*$ decreases with longer refractory periods; see green markers in Fig.~\ref{fig7}b. In this case, $r_\eta^*$ is implicitly defined by
\begin{equation}\label{eq:rstar_eta_cons}
    \e^{r_\eta^*L/v}[Lr_\eta^*(\eta+r_\eta^*)-\eta v]=-\eta\rho_0v
\end{equation}
which is obtained by taking $V\to\infty$ in \eqref{TrnV} and finding the zero of its $r$ derivative.

\section{Target arrival statistics under non-conservative directed search}\label{sec:non-conservative}
In this section we turn to the NCDS process shown in Fig.~\ref{fig3}, where mortal particles are inserted into the common node at rate $\lambda$ and die at rate $\mu$. They also independently reset to the common node either instantaneously at rate $r$ or with the resetting delays defined in section \ref{subsec:single-delays}. As there is a non-zero probability that particles in the right-hand branch reach the target and deliver their cargo before dying, this results in the accumulation of resources within the target. The aim of this section is to characterize the continuous delivery of cargo by these mortal agents. We begin by considering a macroscopic PDE model of the directed search process and determine the stationary flux into the target. The latter can be identified as the mean target arrival rate.

\subsection{Mean target arrival rate with instantaneous stochastic resetting}
Let $c_+(x,t)$, $x\in [0,L)$, denote the concentration of particles in the right-hand branch and $c_-(z,t)$, $z\in [0,\infty)$, denote the corresponding concentration in the left-hand branch. The macroscopic evolution equations take the form
\begin{subequations}
  \begin{align}
    \frac{\partial c_+}{\partial t} &= - v \frac{\partial c_+}{\partial x} - (r+\mu)  c_+  , \quad x\in (0,L),\label{C1}\\ 
    \frac{\partial c_-}{\partial t} &= -v \frac{\partial c_-}{\partial z} - (r +\mu)c_-  ,\quad  z\in (0,\infty),\label{C2}
  \end{align}
together with the boundary conditions
\begin{equation}\label{C3}
  vc_+(0,t)=\rho_0 (\lambda+rN(t)),\quad vc_-(0,t)=(1-\rho_0)(\lambda+rN(t)),
\end{equation}
\end{subequations}
and the initial conditions $c_+(x,0)=c_-(z,0)=0$ for $x\in (0,L]$ and $z >0$. Here $N(t)$ is the number of active particles at time $t$,
\begin{equation}
  N(t)=\int_0^Lc_+(x,t)\,\dd x+\int_0^{\infty} c_-(z,t)\,\dd z.
\end{equation}
The stationary flux into the target is given by
\begin{equation}
  J_L=vc_+^*(L),
\end{equation}
where
\begin{subequations}
  \begin{align}
    v \frac{dc_+^*}{dx} + (r+\mu)  c_+^*=0  , \quad x\in (0,L),\label{ssC1}\\ 
    v \frac{dc_-^*}{d z} + (r +\mu)c_- ^*=0,\quad  z\in (0,\infty),\label{ssC2}
  \end{align}
together with the boundary conditions
  \begin{equation}\label{ssC3}
    vc_+^*(0)=\rho_0 (\lambda+rN^*),\quad vc^*_-(0)=(1-\rho_0)(\lambda+rN^*).
  \end{equation}
\end{subequations}
In \eqref{ssC3} $N^*$ is the stationary number of particles in the domain. Formally comparing with the Laplace transformed equations \eqref{LT1}--\eqref{LTBC} for fixed $s$, we can map $c_+^*(x)\rightarrow\lambda  \p_{+}(x,\mu) $, $c_-^*(z) \rightarrow \lambda \p_{-}(z,\mu)$, and $N^*\rightarrow \lambda \Q(\mu)$.

Combining the mapping of $c_+^*(x)$ with the Laplace transform of \eqref{fQ} therefore implies that
\begin{equation}
\label{ss}
  J_L=\lambda v \p_+(L,\mu)=\lambda \widetilde{f}(\mu),
\end{equation}
with $\widetilde{f}(\mu)$ as in \eqref{fs}. In particular, the stationary flux into the target is equal to the insertion rate $\lambda$ multiplied by the $\mu$-Laplace transform of the FPT density for a single particle with instantaneous resetting and no mortality. Moreover, the stationary mean number of active particles is
\begin{equation}\label{Nstar}
  N^*=\lambda \Q(\mu)=\frac{\lambda (1-\widetilde{f}(\mu))}{\mu}.
\end{equation}
Critically, $\widetilde{f}(\mu)$ depends on the resetting rate $r$, so likewise do $J_L$ and $N^*$.

\begin{figure}[ht!]
    \centering
        \includegraphics[width=0.85\textwidth]{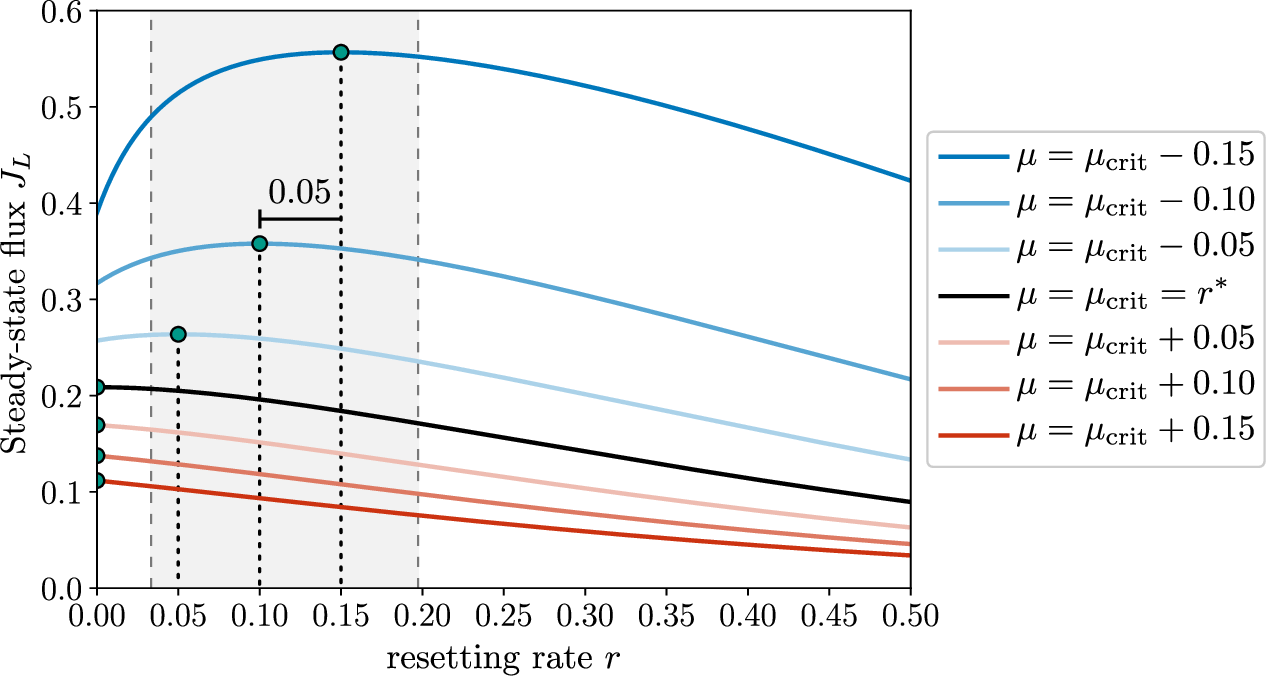}
    \caption{Stationary flux as a function of resetting rate in NCDS with instantaneous resetting and various mortality rates. Blue curves show the non-monotonic behavior of $J_L$ as a function of $r$ when $\mu<\mu_{\textup{crit}}$ while red curves show the monotonically decreasing behavior of $J_L$ as a function of $r$ when $\mu>\mu_{\textup{crit}}$. The black curve represents this phase transition at $\mu=\mu_{\textup{crit}}$. The green markers represent the stationary flux at the optimal resetting rate given by \eqref{rmustar}. The gray shaded area represents the regime of biologically feasible parameters for cytoneme-mediated transport (see section \ref{sec:cytoneme}). We set $L=25$, $v=6$, $\rho_0=0.5$, and $\lambda=0.9$}
    \label{fig8}
\end{figure}

Analogous to the single-particle setting without delays presented in section \ref{subsec:single-instantaneous}, a natural question in NCDS is whether there is non-monotonicity in the stationary target flux with respect to the resetting rate. Setting the $r$-derivative of $J_L$ from \eqref{ss} to zero yields the optimal resetting rate
\begin{equation}\label{rmustar}
    r_\mu^* = \frac{v}{L}[1+W_0(-\rho_0/e)] - \mu \equiv r^* - \mu,
\end{equation}
where $r^*$ is the optimal resetting rate for the single-particle case as in \eqref{rstar}. A few comments are in order: First, we note that $r_\mu^*$ is entirely independent of the insertion rate $\lambda$. While this property is mathematically obvious from \eqref{ss}, owing to the independence of $\widetilde{f}$ from $\lambda$, it can be physically interpreted by the fact that resetting serves to optimize at the level of an individual particle rather than at the system level. Second, instantaneous resetting increases the stationary flux in the non-conservative setting only if the mortality rate does not exceed the single-particle optimal resetting rate, \emph{i.e.}~when
\begin{equation}\label{eq:mu_crit}
    \mu < \mu_{\textup{crit}} = r^*.
\end{equation}
That is, mortality rates greater than $r^*$ induce monotonicity in the stationary flux with respect to the resetting rate. We illustrate this phase transition around the critical mortality rate $\mu_\textup{crit}$ in Fig.~\ref{fig8}. Following \eqref{rmustar}, it is clear that the optimal resetting rate $r_\mu^*$ decreases linearly with $\mu$ from $r^*$ to zero. Once $\mu\geq\mu_{\textup{crit}}$, the stationary flux monotonically decreases with the resetting rate and $r_\mu^*\equiv0$.

\newpage
\subsection{Mean target arrival rate with resetting delays}
We now introduce finite return times and refractory periods into the non-conservative search model. As in subsection \ref{subsec:single-delays}, we assume that upon resetting the particle returns to the common node at finite speed $V$ and that, once it arrives, it waits there for an exponentially distributed time with rate $\eta$ before reentering the right branch with probability $\rho_0$ and the left branch with probability $1-\rho_0$.

Analogous to subsection \ref{subsec:single-delays}, let $c_+(x,t)$ and $b_+(x,t)$, $x\in[0,L]$, denote the concentrations of particles in the right branch moving in the anterograde and retrograde directions, respectively. The corresponding left branch quantities are $c_-(z,t)$ and $b_-(z,t)$, $z\in[0,\infty)$. We further denote by $n(t)$ the number of particles in the refractory state at time $t$. The macroscopic evolution equation therefore takes the form
\begin{subequations}
  \begin{align}
    &\frac{\partial c_+}{\partial t} = - v\frac{\partial c_+}{\partial x} - (r+\mu)  c_+ ,\quad \frac{\partial b_+}{\partial t} = V \frac{\partial b_+}{\partial x} - \mu b_+ + r c_+ ,\quad x\in (0,L),\\ 
    &\frac{\partial c_-}{\partial t} = -v \frac{\partial c_-}{\partial z} - (r+\mu) c_-,\quad \frac{\partial b_-}{\partial t} = V \frac{\partial b_-}{\partial z} - \mu b_- + r c_- ,\quad z\in (0,\infty),\\
    &\frac{\dd n(t)}{\dd t}= V[b_+(0,t) + b_-(0,t)] - (\mu+\eta) n(t),
  \end{align}
together with the absorbing boundary condition $b_+(L,t)=0$ and sticky boundary conditions
  \begin{equation}
    v c_+(0,t)=\rho_0[\lambda + \eta n(t)],\quad  v c_-(0,t)=(1-\rho_0)[\lambda +\eta n(t)],
  \end{equation}
\end{subequations}
and the initial conditions $c_+(x,0)=b_+(x,0)=0$ for $x\in(0,L)$, $c_-(z,0)=b_-(z,0)=0$ for $z\in(0,\infty)$, and $n(0)=0$.

The steady state behavior can be determined via
\begin{subequations}
\begin{align}
    &v\frac{\partial c^*_+}{\partial x} + (r+\mu)c^*_+ = 0, \quad V\frac{\partial b^*_+}{\partial x} - \mu b^*_+ = -rc^*_+, \quad x\in (0,L),\\
    &v\frac{\partial c^*_-}{\partial z} + (r+\mu)c^*_- = 0, \quad V\frac{\partial b^*_-}{\partial z} - \mu b^*_- = -rc^*_-, \quad z\in (0,\infty),
\end{align}
together with the boundary conditions
\begin{align}
    vc_+^*(0) = \rho_0(\lambda + \eta n^*),\quad vc_-^*(0) = (1-\rho_0)(\lambda + \eta n^*),
\end{align}
\end{subequations}
where $n^*$ is the stationary number of particles in the refractory state. Formally comparing with the Laplace transformed equations \eqref{LTA1}--\eqref{LTA4} for fixed $s$, we can map $c_+^*(x) \rightarrow \lambda \widetilde{p}_+(x,\mu)$, $c_-^*(z) \rightarrow \lambda \widetilde{p}_-(z,\mu)$, $b_+^*(x)\rightarrow\lambda \widetilde{q}_+(x,\mu)$, $b_-^*(z)\rightarrow\lambda \widetilde{q}_-(z,\mu)$, and $n^*\rightarrow\lambda \widetilde{P}_0(\mu)$. This mapping implies that the stationary flux into the target is given by
\begin{equation}
\label{ss_delays}
  J_L= v c_+^*(L)=  v\lambda\widetilde{p}_+(L,\mu) = \lambda\widetilde{f}(\mu;\eta,V),
\end{equation}
with $\widetilde{f}(\mu;\eta,V)$ as in \eqref{fs2}. 

It remains to determine the corresponding mapping for the stationary total number of active particles $N^*$. With resetting delays from finite return times and refractory periods, the total number of particles at time $t$ satisfies
\begin{align}
    N(t) = \int_0^L [c_+(x,t)+b_+(x,t)]\, \dd x + \int_0^{\infty} [c_-(z,t)+b_-(z,t)]\,\dd z + n(t).
\end{align}
Using the quantities which have already been mapped between the conservative and non-conservative systems, we take the Laplace transform of the single-particle survival probability \eqref{Qdelay} and scale by $\lambda$ to yield
\begin{align} \label{Ndelays}
    N^* = \lambda \widetilde{Q}(\mu;\eta,V) = \frac{\lambda (1-\widetilde{f}(\mu;\eta,V))}{\mu}.
\end{align}

Analogous to the single-particle setting with delays in section \ref{subsec:single-delays}, a natural question in NCDS is whether the stationary target flux exhibits non-monotonicity with respect to the resetting rate. We first consider the case of finite return times with no refractory period. Taking $\eta\to\infty$ and setting the $r$-derivative of $J_L$ in \eqref{ss_delays} to zero we obtain the resetting rate that maximizes this flux,
\begin{align} \label{rmustar_V}
    r_{\mu;V}^* = r^* - \mu\Big(1+\frac{v}{V}\Big),
\end{align}
where $r^*$ is the optimal resetting rate in the single-particle instantaneous resetting case given by \eqref{rstar}. It is clear from \eqref{rmustar_V} that the optimal rate $r_{\mu;V}^*$ is independent of the insertion rate $\lambda$, that finite returns always decrease $r_{\mu;V}^*$, and finally that resetting with finite returns increases the NCDS stationary flux only if
\begin{equation}\label{eq:mu_crit_V}
    \mu < \mu_{\textup{crit}}^{(V)} = \frac{r^*V}{v+V}.
\end{equation}

\begin{figure}[ht!]
    \centering
        \includegraphics[width=\textwidth]{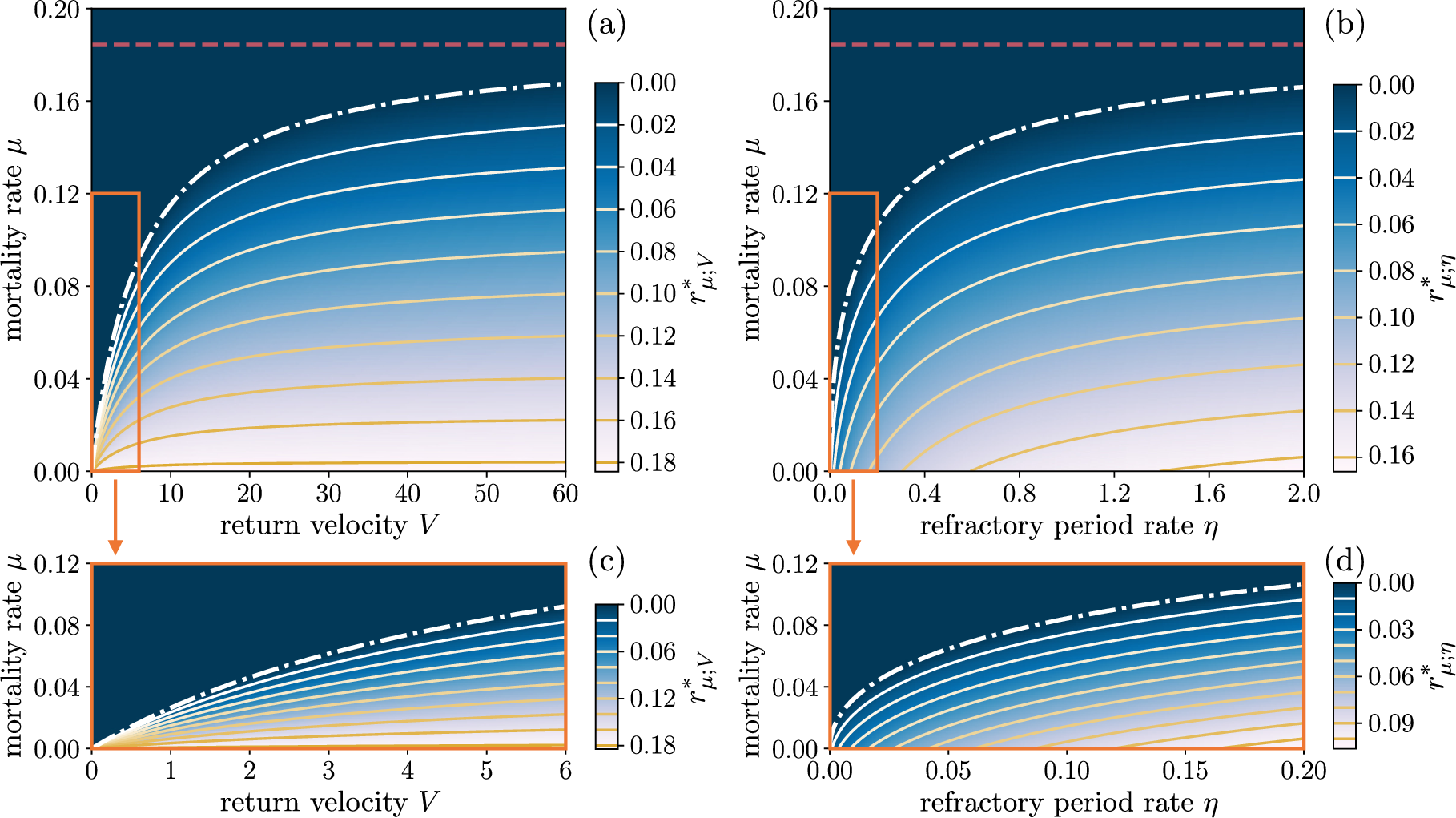}
    \caption{Optimal resetting rate for NCDS with resetting delays. (a) Optimal resetting rate as a function of the return velocity $V$ and mortality rate $\mu$ with no refractory period ($\eta\to\infty$). The white dash-dotted line denotes the critical mortality rate $\mu_{\textup{crit}}^{(V)}$ as in \eqref{eq:mu_crit_V}. (b) Optimal resetting rate as a function of the refractory period rate $\eta$ and mortality rate $\mu$ with instantaneous return ($V\to\infty$). The white dash-dotted line denotes the critical mortality rate $\mu_{\textup{crit}}^{(\eta)}$ as in \eqref{eq:mu_crit_eta}. In both panels the red dashed line represents the optimal resetting rate $r^*$ for the single-particle scenario with no delays \eqref{rstar}. (c) and (d) zoom in to the regime of biologically feasible parameters for cytoneme-mediated transport (see section \ref{sec:cytoneme}). We set $L=25$, $v=6$, $\rho_0=0.5$, and $\lambda=0.9$}
    \label{fig9}
\end{figure}

A few observations are worth noting: First, the relation in \eqref{eq:mu_crit_V} is more restrictive than that of the instantaneous resetting case; see \eqref{eq:mu_crit}. The range of mortality rates for which resetting increases the stationary flux is thus narrower in the finite return velocity setting. This distinction is evident in Fig.~\ref{fig9}a wherein we illustrate a phase diagram of $r_{\mu;V}^*$ as a function of the finite return velocity $V$ and mortality rate $\mu$. In particular the phase space between the red dashed line and white dash-dotted line indicates where monotonicity in the stationary flux with respect to finite return resetting corresponds to non-monotonicity in the analogous instantaneous resetting system. As expected, taking the additional limit $V\to\infty$ recovers the NCDS instantaneous resetting critical mortality rate, $\mu_{\textup{crit}}^{(V)}=r^*\equiv \mu_{\textup{crit}}$. We also see that when $V\gg v$ the optimal resetting rate $r_{\mu;V}^*$ is only weakly dependent on the return velocity for a fixed mortality rate. This behavior is indicated by the roughly horizontal contour lines in Fig.~\ref{fig9}a. Finally, it is evident from \eqref{rmustar_V} that taking $\mu\to0$ recovers the optimal resetting rate of a single immortal particle,  $r_{\mu;V}^*\to r^*$, independent of the return velocity $V$, akin to the analogous MFPT in the single-particle system illustrated in Fig.~\ref{fig7}.

Now we consider the case of finite refractory periods but instantaneous return. Taking $V\to\infty$ and setting the $r$-derivative of $J_L$ in \eqref{ss_delays} to zero we obtain an implicit expression for the optimal resetting rate that maximizes the stationary flux,
\begin{equation}\label{eq:rstar_eta_ncs}
    \e^{(r_{\mu;\eta}^*+\mu)L/v}[L(r_{\mu;\eta}^*+\mu)(\eta+r_{\mu;\eta}^*+\mu)-\eta v]=-\eta\rho_0 v.
\end{equation}
Since this implicit equation is of the same form as \eqref{eq:rstar_eta_cons}, we infer that
\begin{align} \label{rmustar_eta}
    r_{\mu;\eta}^* = r_\eta^* - \mu
\end{align}
where $r_\eta^*$ is the optimal resetting rate for a single immortal particle with finite $\eta$ and $V\to\infty$ as in \eqref{eq:rstar_eta_cons}. This relation immediately yields the critical mortality rate; resetting with finite refractory periods increases the NCDS stationary flux only if
\begin{equation}\label{eq:mu_crit_eta}
    \mu < \mu_{\textup{crit}}^{(\eta)} = r_\eta^*.
\end{equation}

In Fig.~\ref{fig9}b we illustrate the optimal resetting rate $r_{\mu;\eta}^*$ as a function of the refractory period rate $\eta$ and mortality rate $\mu$. Owing to the fact that $r^*_\eta<r^*$ for $\eta>0$, the phase space between the red dashed line and white dash-dotted line indicates where monotonicity in the stationary flux with respect to resetting with refractory periods corresponds to non-monotonicity in the analogous instantaneous resetting system. Akin to Fig.~\ref{fig9}a, taking the additional limit $\eta\to\infty$ recovers the NCDS instantaneous resetting critical mortality rate, $\mu_{\textup{crit}}^{(\eta)}=r^*\equiv \mu_{\textup{crit}}$. Finally, unlike the finite return case, taking $\mu\to 0$ in \eqref{rmustar_eta} yields $r_{\mu;\eta}^*\to r_\eta^*$ which retains dependence on the resetting delay, hence the intersection of nullclines with the $\eta$ axis ($\mu=0$) in Fig.~\ref{fig9}b.

\section{Comparison of non-conservative directed search with sequential search-and-capture}\label{sec:comparison}
Until now, we have been concerned with characterizing target arrival times of directed search in the single-particle and non-conservative settings separately. The goal of this section is to systematically compare the two. Stitching together successive rounds of single-particle directed search yields a so-called sequential search-and-capture (SSAC) process \citep{Bressloff19,Bressloff20} whose inter-arrival times can be computed from the FPT distribution derived in section \ref{sec:single-res}. In this way, we can directly compare NCDS and SSAC target inter-arrival statistics.

We begin by exploiting a queueing theoretical framework to characterize the full NCDS target inter-arrival time distribution, beyond the mean rate developed in section \ref{sec:non-conservative}. Choosing the insertion and mortality rates so that there is one searcher on average in the stationary regime, we then compare the efficiencies of NCDS and SSAC, and quantify the corresponding fluctuations about their mean rates.

\subsection{Full probabilistic description of inter-arrival times} \label{fullprob}
\paragraph{Non-conservative directed search}
The stationary flux $J_L$ gives only the mean target arrival rate in the large time limit. In order to characterize the full target arrival statistics of the counting process, we exploit a natural mapping between NCDS and queueing theory, which was previously introduced in greater generality by \cite{Giral26b}. To summarize, a queueing process is uniquely determined by its distribution of customer arrivals, service time distribution, and number of servers. We identify the search domain $\Omega$ as the queue and particles in $\Omega$ as the customers. New customer arrivals are therefore governed by Markovian (M) insertion events. On the other hand, the service times, which correspond to the times particles spend in $\Omega$ before being permanently removed by either hitting the target or by mortality are described by the FPT density $f_{\mu}(t;\eta,V)$ of a more general ($G$) non-Markovian stochastic process. Finally, since the domain $\Omega$ can contain arbitrarily many independent particles simultaneously, it follows that the queue has infinitely many servers. Using standard mathematical notation, we thus have an $M/G/\infty$ queue \citep{Cooper81}.

We now state one of the major results that emerges from mapping NCDS to an $M/G/\infty$ queue \citep{Giral26b}: The number of departures from the system up to time $t$, whether from mortality or target encounters, $D(t)$, is a nonhomogeneous Poisson process with mean intensity function \citep{Palm38,Crawford81,Carillo91}
\begin{equation}\label{eq:Dtmeanfunc}
    \mathbb{D}(t):=\mathbb{E}[D(t)]=\lambda \int_0^t\, \dd t'[1-\e^{-\mu t'}Q(t';\eta,V)],
\end{equation}
where $Q(t;\eta,V)$ is the single immortal particle survival probability with resetting delays as in \eqref{Qdelay}. (The case with instantaneous resetting and no refractory periods can be obtained in the zero-delay limit $\eta\to\infty$ and $V\to\infty$.)

Since the insertion process is homogeneous Poisson and the particles leave $\Omega$ independently, we can exploit the thinning property of Poisson processes, which states that randomly removing events from a Poisson process creates two or more independent Poisson processes. In particular, for a process with insertion rate $\lambda$, and with each event kept with probability $p$ and deleted with probability $1-p$, the kept events form a new Poisson process with rate $\lambda p$ and the deleted events form an independent Poisson process with rate $\lambda(1-p)$. We thus infer that target arrivals satisfy a Poisson process with mean function
\begin{align}
    \mathbb{A}(t) :=\lambda \int_0^t \,\dd t'  \int_0^{t'} \dd t''\, \e^{-\mu t''}f(t'';\eta,V). \label{eq:ArrMeanFunc}
\end{align}
In particular, differentiating \eqref{eq:ArrMeanFunc} with respect to time $t$ and taking $t\to\infty$ shows that the stationary inter-arrival statistics correspond to the inter-arrival times of a homogeneous Poisson process with the intensity function (or flux)
\begin{equation}\label{eq:IntensityFuncLambda}
  J_L := \lim_{t\to\infty} \frac{\dd \mathbb{A}(t)}{\dd t}=  \lambda \int_0^\infty \e^{-\mu t'}f(t';\eta,V)\, \dd t' = \lambda \widetilde{f}(\mu;\eta,V),
\end{equation}
which is precisely the mean rate obtained from the macroscopic evolution equation as in \eqref{ss_delays}.

It follows that at large times, the NCDS inter-arrival time density is exponential. In particular, let $\tau_n$ denote the time of the $n$th NCDS target arrival event with $\tau_0\equiv 0$ and define the NCDS inter-arrival times by
\begin{equation}
  \Delta^{\mathrm{NC}}:=\tau_n-\tau_{n-1}, \quad n \in\{1,2,\dots\}.
\end{equation}
Then the NCDS inter-arrival time density satisfies
\begin{equation}
  f_{\Delta^{\mathrm{NC}}}(t)\,\d t:=\lim_{n\to\infty} \mathbb{P}(t<\Delta^{\mathrm{NC}}_n<t+\d t)=J_L\e^{-J_Lt}\,\d t,
\end{equation}
hence the mean and variance of the stationary NCDS inter-arrival times are precisely
\begin{equation}
  \E[\Delta^{\mathrm{NC}}] =\frac{1}{J_L},\quad \mbox{Var}[\Delta^{\mathrm{NC}}] =\frac{1}{J_L^2}.
\end{equation}

\paragraph{Sequential search-and-capture}
Let us now return to the single-particle search process from section \ref{sec:single-res} with the additional assumption that each time the particle arrives at the target, it returns to the node and starts a new excursion \citep{Bressloff19,Bressloff20}. In the same way that resetting delays were prescribed in subsection \ref{subsec:single-delays}, we assume here both finite return and refractory period delays between sequential excursions. The corresponding SSAC inter-arrival times are therefore
\begin{equation}\label{eq:SSAC_IAT}
  \Delta^{\mathrm{C}}_n :=\mathcal T_n+\mathcal{R}_n,\quad n \in\{1,2,\dots\}.
\end{equation}
In \eqref{eq:SSAC_IAT}, $\mathcal T_n$ is the FPT of the $n$th excursion and $\mathcal{R}_n$ is the $n$th refractory period between excursions defined by
\begin{equation}
  \mathcal{R}_n :=\frac{L}{V}+\sigma_n,\quad n \in\{1,2,\dots\}
\end{equation}
where $L/V$ defines the (deterministic) finite return period from the target to the common node and $\sigma_n$ is the refractory period at the node after the $n$th excursion. We take the waiting times to be exponentially distributed with rate $\eta>0$ in agreement with subsection \ref{subsec:single-delays}. This choice implies that the refractory period between excursions is independent of the excursion number (hence we omit the subscript on $\mathcal{R}_n$) and has a shifted exponential distribution
\begin{equation} \label{fR}
  f_\mathcal{R}(t;\eta,V)\,\d t := \mathbb{P}(t<\mathcal{R}<t+\,\d t) =  \eta\,\e^{-\eta(t-L/V)}\mathbbm{1}_{\{t\geq L/V\}}\,\d t
\end{equation}
with mean
\begin{equation}
  \mathbb{E}[\mathcal{R}] = \frac{L}{V}+\eta^{-1}.
\end{equation}

In the same way that the refractory periods are independent of excursion number, so too are the FPTs $\{\mathcal{T}_n\}_{n\geq 1}$, yielding independent and identically-distributed SSAC inter-arrival times,
\begin{align} \label{DelC}
    \Delta^{\mathrm{C}} \equiv \Delta^{\mathrm{C}}_n \overset{d}{=} \mathcal{T} + \mathcal{R},
\end{align}
where $\overset{d}{=}$ denotes equality in distribution. It follows from \eqref{DelC} that the SSAC inter-arrival time density is given by the convolution of the FPT and refractory period densities,
\begin{equation}\label{eq:SSAC_IAT_dens}
  f_{\Delta^{\mathrm{C}}}(t;\eta,V)\,\d t := \mathbb{P}(t<\Delta^{\mathrm{C}}<t+\d t) = (f*f_\mathcal{R})(t;\eta,V)\,\d t.
\end{equation}
Taking the Laplace transform of \eqref{eq:SSAC_IAT_dens} yields a product of the individual densities in Laplace space, which are known from \eqref{fs2} and \eqref{fR},
\begin{equation} \label{ftildeDelC}
  \widetilde{f}_{\Delta^{\mathrm{C}}}(s;\eta,V) =\widetilde{f}(s;\eta,V)\widetilde{f}_\mathcal{R}(s;\eta,V) = \frac{v\eta}{\eta+s}A_+(s)\e^{-(r+s)L/v-sL/V}, 
  \end{equation}
with $A_+(s)$ as in \eqref{eq:Aplus}. We can directly compute the SSAC mean inter-arrival time,
\begin{equation}\label{eq:SSAC_IAT_1E}
  \E[\Delta^{\mathrm{C}}]  = T(r;\eta,V)+ \mathbb{E}[\mathcal{R}] = \Big( 1 + \frac{v}{V}\Big)\frac{\rho_0^{-1}\e^{rL/v}-1}{r} + \frac{\rho_0^{-1}\e^{rL/v}}{\eta},
\end{equation}
and the second moment from \eqref{ftildeDelC} as
\begin{equation} \label{eq:SSAC_IAT_2E}
\begin{split}
    \E[(\Delta^{\mathrm{C}})^2] &= \lim_{s\to 0} \widetilde{f}_{\Delta^{\mathrm{C}}}''(s;\eta,V)\\
    &\qquad = \frac{2\rho_0^{-1}\e^{rL/v}}{r}\left[\left(1+\frac{v}{V}+\frac{r}{\eta}\right)\left(T(r;\eta,V)-\frac{L}{v}\right)+\frac{r}{\eta^2}\right].
\end{split}
\end{equation}
Combining \eqref{eq:SSAC_IAT_1E} and \eqref{eq:SSAC_IAT_2E}, we obtain the SSAC inter-arrival time variance,
\begin{equation}\label{eq:SSAC_IAT_Var}
  \mbox{Var}[\Delta^{\mathrm{C}}] = \E[(\Delta^{\mathrm{C}})^2]-\E[\Delta^{\mathrm{C}}]^2.
\end{equation}

\subsection{Comparing mean inter-arrival times of NCDS and SSAC}\label{sec:4.2}
Recall that the number of particles in NCDS fluctuates about the stationary mean $N^*$ given by \eqref{Ndelays} which we repeat here for clarity,
\begin{equation*}
    N^* = \frac{\lambda (1-\widetilde{f}(\mu;\eta,V))}{\mu}.
\end{equation*}
The stochasticity in the number of particles in NCDS evidently differs from SSAC dynamics in which there is always one particle. To systematically compare NCDS and SSAC, we fix the insertion rate $\lambda$ so that $N^* = 1$. That is, we set
\begin{equation}\label{eq:rate_N1}
  \lambda = \frac{\mu}{1-\widetilde{f}(\mu;\eta,V)}.
\end{equation}
Equation \eqref{eq:IntensityFuncLambda} therefore implies that the stationary NCDS flux with $N^*=1$ is given by
\begin{equation}\label{eq:JL_MFPT}
  J_L = \frac{\mu \widetilde{f}(\mu;\eta,V)}{1-\widetilde{f}(\mu;\eta,V)},
\end{equation}
hence the corresponding stationary mean target inter-arrival time satisfies
\begin{equation} \label{EDelNC}
    \mathbb{E}[\Delta^{\mathrm{NC}}] = \frac{1-\widetilde{f}(\mu;\eta,V)}{\mu \widetilde{f}(\mu;\eta,V)}.
\end{equation}
Equations \eqref{eq:SSAC_IAT_1E} and \eqref{EDelNC} together now enable us to establish when NCDS is faster than SSAC on average, that is, under what conditions the ratio of the mean inter-arrival times is less than one,
\begin{equation}\label{eq:MIAT-ratio}
  R(r;\eta,V):=\frac{\E[\Delta^{\mathrm{NC}}]}{\E[\Delta^{\mathrm{C}}]} < 1.
\end{equation}

\paragraph{With instantaneous resetting}
In the case of instantaneous resetting ($V\to\infty$, $\eta\to\infty$), the mean SSAC inter-arrival time reduces to the mean single-particle FPT without delays,
\begin{equation}\label{eq:SSAC_MIAT_Instant}
    \E[\Delta^{\mathrm{C}}] = \frac{\rho_0^{-1}\e^{rL/v}-1}{r} = T(r).
\end{equation}
On the other hand, taking the instantaneous resetting limit ($V\to\infty$, $\eta\to\infty$) in the stationary mean NCDS inter-arrival time with $N^*=1$ yields
\begin{equation}\label{eq:NCDS_MIAT_Instant}
    \E[\Delta^{\mathrm{NC}}] = T(r+\mu).
\end{equation}

\begin{figure}[ht!]
    \centering
        \includegraphics[width=0.991\textwidth]{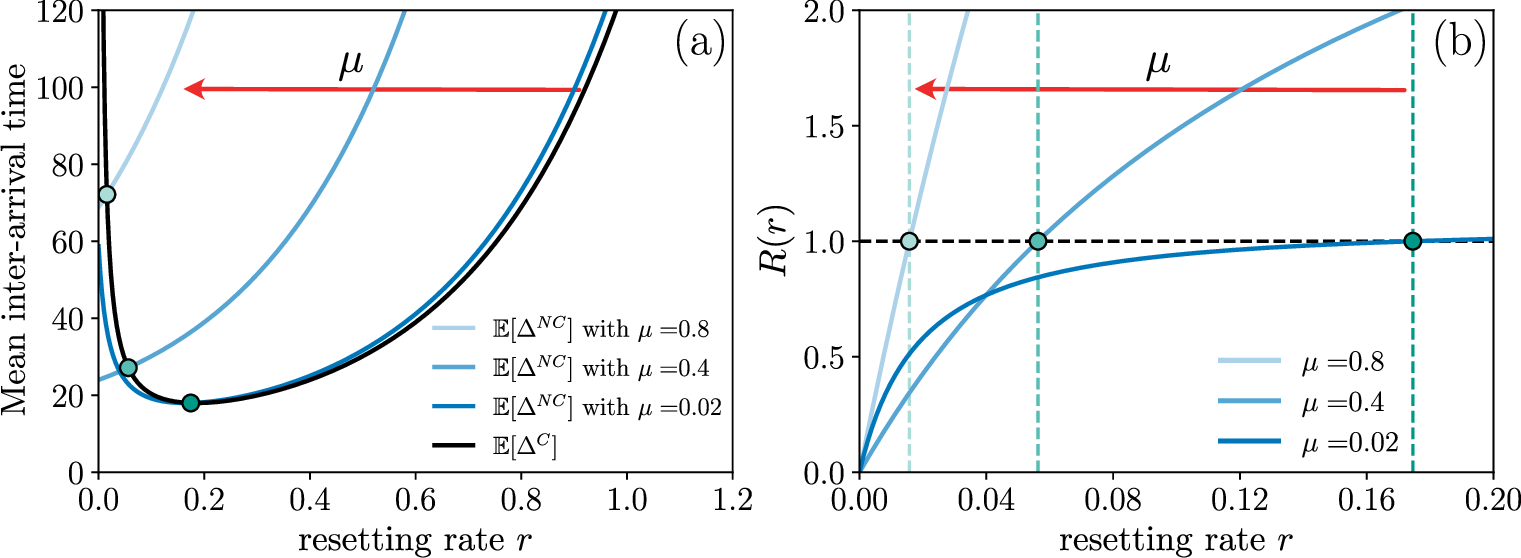}
    \caption{Comparison of mean inter-arrival times for SSAC and NCDS without delays. (a) Mean inter-arrival times of SSAC \eqref{eq:SSAC_MIAT_Instant} and NCDS \eqref{eq:NCDS_MIAT_Instant} as a function of the resetting rate for various mortality rates. (b) Ratio \eqref{eq:MIAT-ratio} between the mean inter-arrival times of NCDS and SSAC. In both panels, green dots denote the resetting rate $r_{\mathrm{eq}}$ \eqref{eq:MIAT_req_instant} beyond which SSAC outpaces NCDS. We set $L=25$, $v=6$, and $\rho_0=0.5$}
    \label{fig10}
\end{figure}

In both \eqref{eq:SSAC_MIAT_Instant} and \eqref{eq:NCDS_MIAT_Instant}, the function $T(\cdot)$ is that of \eqref{Tr}. This similarity implies that mortality in NCDS manifests as an additive factor in the resetting rate of the single-particle search process. As such, increasing $\mu$ by some $\delta\mu$ in NCDS shifts the $\E[\Delta^{\mathrm{NC}}]$ versus resetting curve to the left by exactly $\delta\mu$, as illustrated in Fig.~\ref{fig10}a. This relationship has a significant implication: While the SSAC mean inter-arrival time $\E[\Delta^{\mathrm{C}}]$ blows up in the $r\rightarrow 0$ limit, the analogous NCDS mean inter-arrival time $\E[\Delta^{\mathrm{NC}}]$ remains finite. Hence, fluctuations in the number of particles about unity rescue the single-particle search process from taking arbitrarily long.

Moreover, NCDS outpaces SSAC (at the level of the mean) when
\begin{equation}\label{eq:MIAT_ratio_instant}
  R(r) = \frac{T(r+\mu)}{T(r)} =\left(\frac{r}{r+\mu}\right)\frac{\rho_0^{-1}\e^{(r+\mu)L/v}-1 }{\rho_0^{-1}\e^{rL/v}-1} < 1.
\end{equation}
One can verify that the ratio $R(r)$ monotonically increases with the resetting rate. Moreover, since $R(0)=0$ and $R(r)\to\e^{\mu L/v}>1$ as $r\to\infty$, we infer the existence of a threshold resetting rate $r_{\mathrm{eq}}$ such that if $r\in(0,r_{\mathrm{eq}})$ then NCDS outperforms SSAC. Determining $r_{\mathrm{eq}}$ amounts to solving $R(r_{\mathrm{eq}})=1$, which yields
\begin{equation}\label{eq:MIAT_req_instant}
  r_{\mathrm{eq}}=\frac{\mu}{\e^{\mu L/v}-1} + \frac{v}{L}W_0\left(-\rho_0\frac{\mu L}{v(\e^{\mu L/v}-1)}\e^{-\frac{\mu L}{v(\e^{\mu L/v}-1)}}\right).
\end{equation}
This threshold resetting rate is indicated by green dots in both panels of Fig.~\ref{fig10}.

While not immediately obvious from \eqref{eq:MIAT_req_instant}, it is evident from Fig.~\ref{fig10}b that smaller (but strictly positive) mortality rates yield larger ranges of resetting rates for which NCDS outpaces SSAC. It is, however, also the case that NCDS with small mortality rates yields only marginally different mean inter-arrival times than SSAC, hence the ratio $R(r)$ is roughly unity over a large range of resetting rates. One may therefore be interested in inter-arrival times beyond the mean, which we address in section \ref{sec:cv}.

\paragraph{With refractory periods}
Keeping the assumption $V\to\infty$ but relaxing the resetting process to have finite refractory periods with rate $\eta>0$, we find from \eqref{eq:SSAC_IAT_1E} that the SSAC mean inter-arrival time satisfies
\begin{equation}\label{eq:SSAC_MIAT_refractory}
    \mathbb{E}[\Delta^{\mathrm{C}}] = T(r;\eta)+\eta^{-1}= T(r) + \frac{rT(r)+1}{\eta}.
\end{equation}
This expression has a clear physical interpretation: The mean SSAC inter-arrival time is simply that corresponding to instantaneous resetting with an additive term accounting for the average time spent in the refractory period. One can verify that the average number of resets between target encounters is given by $rT(r)+1$, each of which lasts an average time of $1/\eta$.

We similarly find from \eqref{EDelNC} that the analogous NCDS mean inter-arrival time is given by
\begin{equation}\label{eq:NCDS_MIAT_refractory}
    \mathbb{E}[\Delta^{\mathrm{NC}}] = \frac{\eta}{\mu+\eta}T(r+\mu;\eta) = T(r+\mu) + \frac{r}{\mu+\eta}T(r+\mu).
\end{equation}
As in the delay-free setting, we have in the refractory period scenario that while the mean SSAC inter-arrival time diverges as $r\to0$, the analogous mean NCDS inter-arrival time is finite. We moreover observe that taking the $\mu\to 0$ limit in \eqref{eq:NCDS_MIAT_refractory} nearly recovers \eqref{eq:SSAC_MIAT_refractory}; the difference is an additive term of $1/\eta$ which denotes the refractory period between a target encounter and starting anew in SSAC, which is absent from NCDS. At the level of the mean, the presence of minimal mortality in NCDS with refractory periods is therefore roughly a perturbation of SSAC with refractory periods, mimicking the true perturbative nature of mortality in the no delays setting.

Now combining \eqref{eq:SSAC_MIAT_refractory} and \eqref{eq:NCDS_MIAT_refractory} yields the following expression for the ratio of mean inter-arrival times,
\begin{equation}\label{eq:MIAT_ratio_refractory}
  R(r;\eta) = \frac{\eta(r+\mu+\eta)T(r+\mu)}{(\mu+\eta)[(r+\eta)T(r)+1]} =\frac{r\eta (r+\mu+\eta) \left(\e^{(r+\mu)L/v}-\rho_0\right)}{(r+\mu)(\mu+\eta)\left[(r+\eta) \e^{rL/v}-\eta\rho_0\right]}.
\end{equation}
Understanding when the ratio in \eqref{eq:MIAT_ratio_refractory} is less than one, \emph{i.e.}~when NCDS outpaces SSAC, is more subtle than the no-delays setting, owing to the additional parameter $\eta$. Fortunately there is much to glean from analyzing the behavior of $R(r;\eta)$ in the $r\to\infty$ limit,
\begin{equation}\label{eq:MIAT_ratio_refractory_lim}
  R(\infty;\eta):=\lim_{r\to\infty}R(r;\eta) = \frac{\eta\,\e^{\mu L/v}}{\eta+\mu}.
\end{equation}
In particular, since $R(0;\eta)\!=\!0$ and $R(r;\eta)\!\leq\! R(\infty;\eta)$ for all $r\!\geq\!0$, we can use $R(\infty;\eta)$ to analytically establish the subset of the $(\eta,\mu)$-plane in which NCDS outpaces SSAC for all resetting rates. That is, from \eqref{eq:MIAT_ratio_refractory_lim} we have that $R(\infty;\eta)\le1$ if
\begin{equation}\label{eq:NCDS_mu_ratio}
  \mu<\mu_\infty^{(\eta)} = -\eta-\frac{v}{L}W_{-1}\left(-\frac{\eta L}{v}\,\e^{-\eta L/v}\right),
\end{equation}
where $W_{-1}$ denotes the secondary branch of the Lambert $W$ function.

\begin{figure}[ht!]
    \centering
        \includegraphics[width=\textwidth]{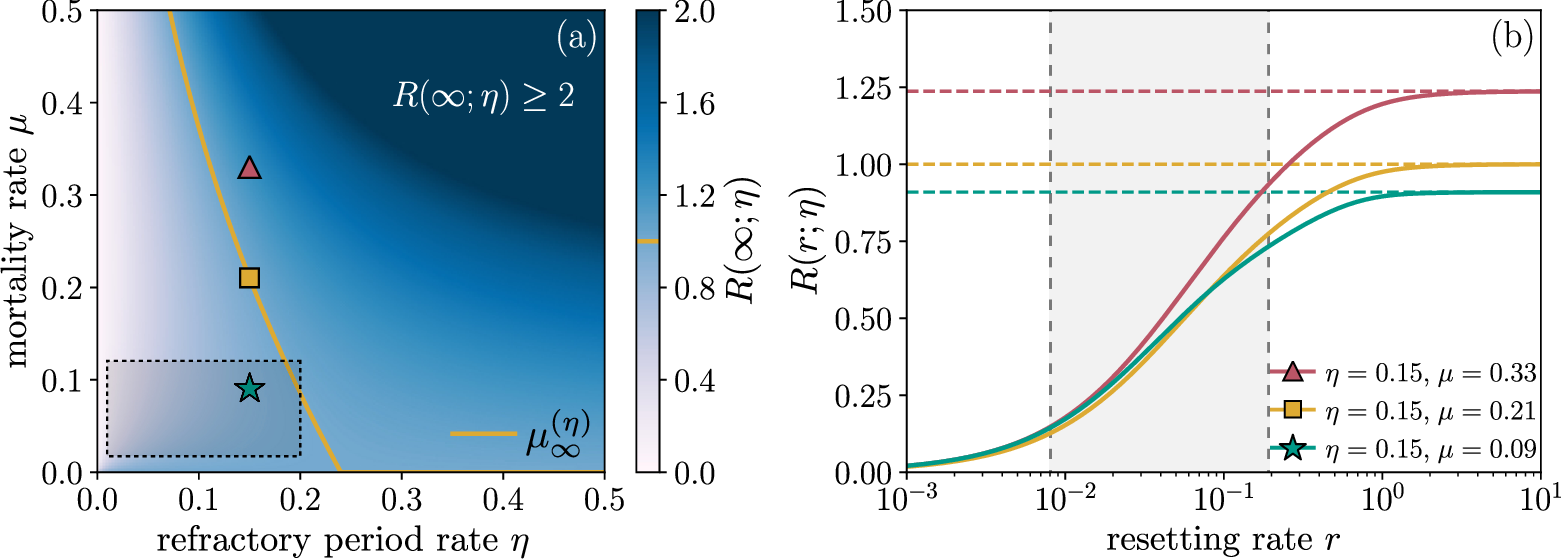}
    \caption{Comparison of mean inter-arrival times for SSAC and NCDS with refractory periods. (a) Contour plot of $R(\infty;\eta)$ with respect to the refractory period rate $\eta$ and mortality rate $\mu$. The yellow curve denotes $\mu_\infty^{(\eta)}$ as in \eqref{eq:NCDS_mu_ratio}, indicative of NCDS and SSAC having equivalent mean inter-arrival times in the large-$r$ limit. The markers represent different parameter pairs $(\eta,\mu)$ corresponding to the curves in panel (b). The gray dashed box contains the estimated biologically feasible range of parameters for cytoneme-mediated transport (see section \ref{sec:cytoneme}). (b) Plots of $R(r;\eta)$ with different parameter pairs represented by the markers in panel (a). Each curve converges to its limiting value $R(\infty;\eta)$. The red curve, corresponding to the red triangle marker in panel (a) above the separatrix, exhibits a phase transition across $R(r;\eta)=1$, meaning that only a finite range of resetting rates for those values of $\eta$ and $\mu$ cause NCDS to outpace SSAC. The gray shaded area in (b) represents the regime of biologically feasible parameters for cytoneme-mediated transport (see section \ref{sec:cytoneme}). We set $L=25$, $v=6$, and $\rho_0=0.5$}
    \label{fig11}
\end{figure}

In Fig.~\ref{fig11}a we illustrate a phase diagram of $R(\infty;\eta)$ in the $(\eta,\mu)$-plane wherein the yellow curve denotes the transition mortality rate $\mu_\infty^{(\eta)}$ in \eqref{eq:NCDS_mu_ratio}. Below the yellow curve, NCDS outpaces SSAC for all resetting rates. Since this curve intersects the $\mu=0$ axis at $\eta=v/L$, we infer that when $\eta>v/L$ there always exist resetting rates for which SSAC outpaces NCDS, regardless of the mortality rate $\mu$. We further illustrate this behavior in Fig.~\ref{fig11}b which shows how the ratio $R(r;\eta)$ evolves with $r$ for various parameter pairs $(\eta,\mu)$. While NCDS always outpaces SSAC for parameter pairs $(\eta,\mu)$ below the separatrix, above this curve there still exists a range of resetting rates for which NCDS outpaces SSAC (see red curve). Hence, despite the nontrivial influence of refractory periods on the relative mean inter-arrival times of NCDS and SSAC, much of the parameter space yields faster arrivals via NCDS than SSAC.

\paragraph{With finite return velocity}
If instead we take $\eta\to\infty$ and keep the return velocity $V$ finite, we have from \eqref{eq:SSAC_IAT_1E} that the SSAC mean inter-arrival time satisfies
\begin{equation}\label{eq:SSAC_MIAT_finite_return}
    \mathbb{E}[\Delta^{\mathrm{C}}] = T(r;V)+L/V= T(r)+\frac{v}{V}T(r),
\end{equation}
which is simply the instantaneous resetting SSAC mean inter-arrival time with an additive term accounting for the average time spent returning to the node following a reset event.

Similarly, from \eqref{EDelNC}, the analogous NCDS mean inter-arrival time is
\begin{align}\label{eq:NCDS_MIAT_finite_return}
    \begin{split}
    \mathbb{E}[\Delta^{\mathrm{NC}}] &= \frac{\mu(v+V)(\rho_0^{-1}\e^{(r+\mu)L/v}-1)+rV(\e^{-\mu L/V}-1)}{\mu(rV+\mu(v+V))}\\
    &\qquad =\Big(1+\frac{rv}{rV+\mu(v+V)}\Big)T(r+\mu) + \frac{rV(\e^{-\mu L/V}-1)}{\mu(rV+\mu(v+V))}.
    \end{split}
\end{align}
As in the no-delays and finite refractory period settings, we have here in the finite return velocity setting that while the mean SSAC inter-arrival time diverges as $r\to0$, the analogous mean NCDS inter-arrival time is finite. We moreover observe, similar to the finite refractory period setting, that taking the $\mu\to 0$ limit in \eqref{eq:NCDS_MIAT_finite_return} nearly recovers \eqref{eq:SSAC_MIAT_finite_return}; the difference is an additive term of $L/V$ which denotes the return time in SSAC between a target encounter and starting anew. Hence, at the level of the mean, the presence of minimal mortality in NCDS with finite return velocity is roughly a perturbation of SSAC with finite return velocity.

Combining \eqref{eq:SSAC_MIAT_finite_return} and \eqref{eq:NCDS_MIAT_finite_return} yields the following expression for the ratio of mean inter-arrival times,
\begin{equation}\label{eq:MIAT_ratio_finite_return}
    R(r;V) = \frac{r V \left(\mu  (v+V) \e^{(r+\mu)L/v}+\rho_0r V \e^{-\mu L/V}-\rho_0[r V+\mu  (v+V)]\right)}{\mu  (v+V) \left(\e^{rL/v}-\rho_0\right) (rV+\mu  (v+V))}
\end{equation}
We again focus our analysis on the large-$r$ behavior of the mean inter-arrival time ratio,
\begin{equation}\label{eq:MIAT_ratio_finite_return_lim}
R(\infty;V):=\lim_{r\to\infty}R(r;V)=\e^{\frac{\mu L}{v}},
\end{equation}
which satisfies $R(0;V)=0$ and $R(r;V)\leq R(\infty;V)$ for all $r\geq 0$. Since the right-hand side of \eqref{eq:MIAT_ratio_finite_return_lim} exceeds one for all $\mu>0$, we infer that in the finite return velocity setting NCDS never outpaces SSAC for all resetting rates. Instead, it only does so over finite resetting rate intervals.

\begin{figure}[b!]
    \centering
        \includegraphics[width=\textwidth]{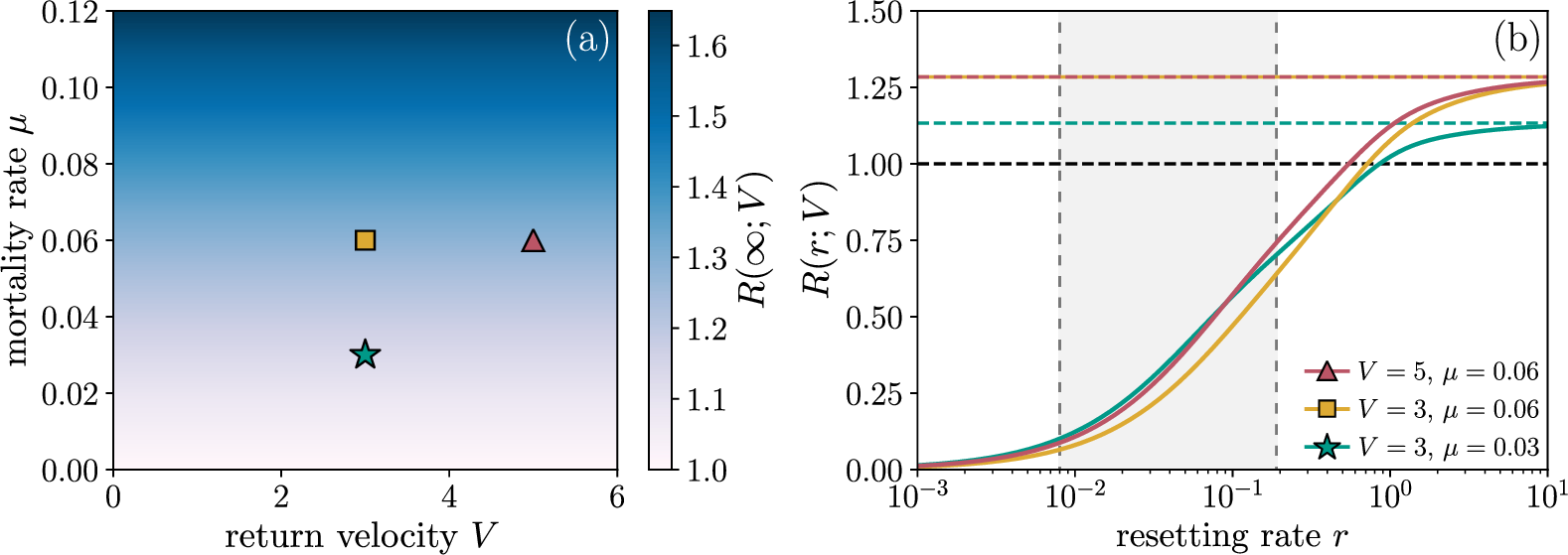}
    \caption{Comparison of mean inter-arrival times for SSAC and NCDS with finite return velocity. (a) Contour plot of $R(\infty;V)$ with respect to the return velocity $V$ and mortality rate $\mu$. In this setting SSAC always outpaces NCDS beyond a certain resetting rate. The markers represent different parameter pairs $(V,\mu)$ corresponding to the curves in panel (b). (b) Plots of $R(r;V)$ with different parameter pairs represented by the markers in panel (a). Each curve converges to its limiting value $R(\infty;V)$ which always exceeds one, highlighting how NCDS outpaces SSAC only in a finite range of resetting rates. The gray shaded area represents the regime of biologically feasible parameters for cytoneme-mediated transport (see section \ref{sec:cytoneme}). We set $L=25$, $v=6$, and $\rho_0=0.5$}
    \label{fig12}
\end{figure}

We illustrate this behavior in Fig.~\ref{fig12}a, which depicts a phase diagram of $R(\infty;V)$ in the $(V,\mu)$-plane. Nowhere on the plane is $R(\infty;V)$ less than one, hence SSAC eventually outpaces NCDS for sufficiently large resetting rates. Moreover, notice the independence of $R(\infty;V)$ from the return velocity $V$. This independence means that for a fixed mortality rate, the ratio of the mean inter-arrival times converges to the same value in the $r\to\infty$ limit regardless of $V$. However, the finite-$r$ curves of $R(r;V)$ will differ. We illustrate this behavior in Fig.~\ref{fig12}b which shows how the ratio $R(r;V)$ evolves for various parameter pairs $(V,\mu)$. Parameter pairs $(V_1,\mu)$ and $(V_2,\mu)$ with $V_1\neq V_2$ have the same limiting value $R(\infty;V)$ but differ for finite $r$ (see solid red and yellow curves).

Altogether the finite return velocity setting tells a different story than the finite refractory period setting: Only for a finite range of resetting rates does NCDS outpace SSAC at the level of mean inter-arrival times. Remarkably this behavior does not depend on the return velocity itself; the mere finiteness of $V$ imposes a strict limitation on the target arrival performance of NCDS.

\subsection{Comparing NCDS and SSAC beyond the mean} \label{sec:cv}
As detailed in the previous subsection, NCDS with small mortality rates yields only marginally different mean inter-arrival times than SSAC. This remarkable similarity in the no-delays, finite refractory period, and finite return velocity settings raises the question of how their behavior compares beyond the mean. We established in section \ref{fullprob} that despite the complexity of NCDS breaking conservation of particles, the stationary inter-arrival times are exactly exponentially distributed. On the other hand, we found the stationary inter-arrival time distribution of SSAC to be non-exponential.

One way to quantify the deviation of SSAC from the exponential nature of NCDS is through the coefficient of variation (CV), which characterizes the spread of a distribution about its mean and is defined by
\begin{align} \label{cvdef}
    \mbox{CV}^\mathrm{X}(r;\eta,V) := \frac{\sqrt{\mbox{Var}[\Delta^\mathrm{X}]}}{\E[\Delta^\mathrm{X}]},
\end{align}
with $\mathrm{X}=\mathrm{C}$ for SSAC and $\mathrm{X}=\mathrm{NC}$ for NCDS. The inter-arrival time CV of NCDS is simply one,
\begin{align}
    \mbox{CV}^{\mathrm{NC}}(r;\eta,V) = 1.
\end{align}
We note that the NCDS CV is independent of resetting delays and the resetting rate itself, which is not true of SSAC.

Substituting the expressions for $\E[\Delta^{\mathrm{C}}]$ in \eqref{eq:SSAC_IAT_1E} and $\mbox{Var}[\Delta^{\mathrm{C}}]$ in \eqref{eq:SSAC_IAT_Var} into \eqref{cvdef}, we obtain the SSAC CV,
\begin{equation}
\begin{split}
    \mbox{CV}^{\mathrm{C}}(r;\eta,V) = \Bigg(&\frac{2\rho_0^{-1}\e^{rL/v}}{\left(T(r;\eta,V)+L/V+\eta^{-1}\right)^2}\\
    &\times\left[\left(\frac{1+v/V}{r}+\frac1\eta\right)\left(T(r;\eta,V)-\frac{L}{v}\right)+\frac{1}{\eta^2}\right]-1\Bigg)^{1/2}.
\end{split}
\end{equation}
From this expression we obtain the SSAC CV for the settings with finite refractory periods, finite return velocity, and no resetting delays as
\begin{subequations}
\begin{align}
    \mbox{CV}^{\mathrm{C}}(r;\eta) &:=\lim_{V\to\infty}\mbox{CV}^{\mathrm{C}}(r;\eta,V)\\ &\qquad= \left(\frac{2\rho_0^{-1}\e^{rL/v}}{(T(r;\eta)+\eta^{-1})^2}\left[\left(\frac1r+\frac1\eta\right)\left(T(r;\eta)-\frac{L}{v}\right)+\frac{1}{\eta^2}\right]-1\right)^{1/2},\nonumber\\
    \mbox{CV}^{\mathrm{C}}(r;V) &:=\lim_{\eta\to\infty}\mbox{CV}^{\mathrm{C}}(r;\eta,V)= \left(\frac{\e^{2rL/v}-2\rho_0\frac{rL}{v}\e^{rL/v}-\rho_0^2}{\left(\e^{rL/v}-\rho_0\right)^2}\right)^{1/2},\\
    \mbox{CV}^{\mathrm{C}}(r) &:= \lim_{\substack{V\to\infty\\\eta\to\infty}}\mbox{CV}^{\mathrm{C}}(r;\eta,V) = \left(\frac{\e^{2rL/v}-2\rho_0\frac{rL}{v}\e^{rL/v}-\rho_0^2}
{\left(\e^{rL/v}-\rho_0\right)^2}\right)^{1/2}.
\end{align}
\end{subequations}

\begin{figure}[b!]
    \centering
        \includegraphics[width=0.99\textwidth]{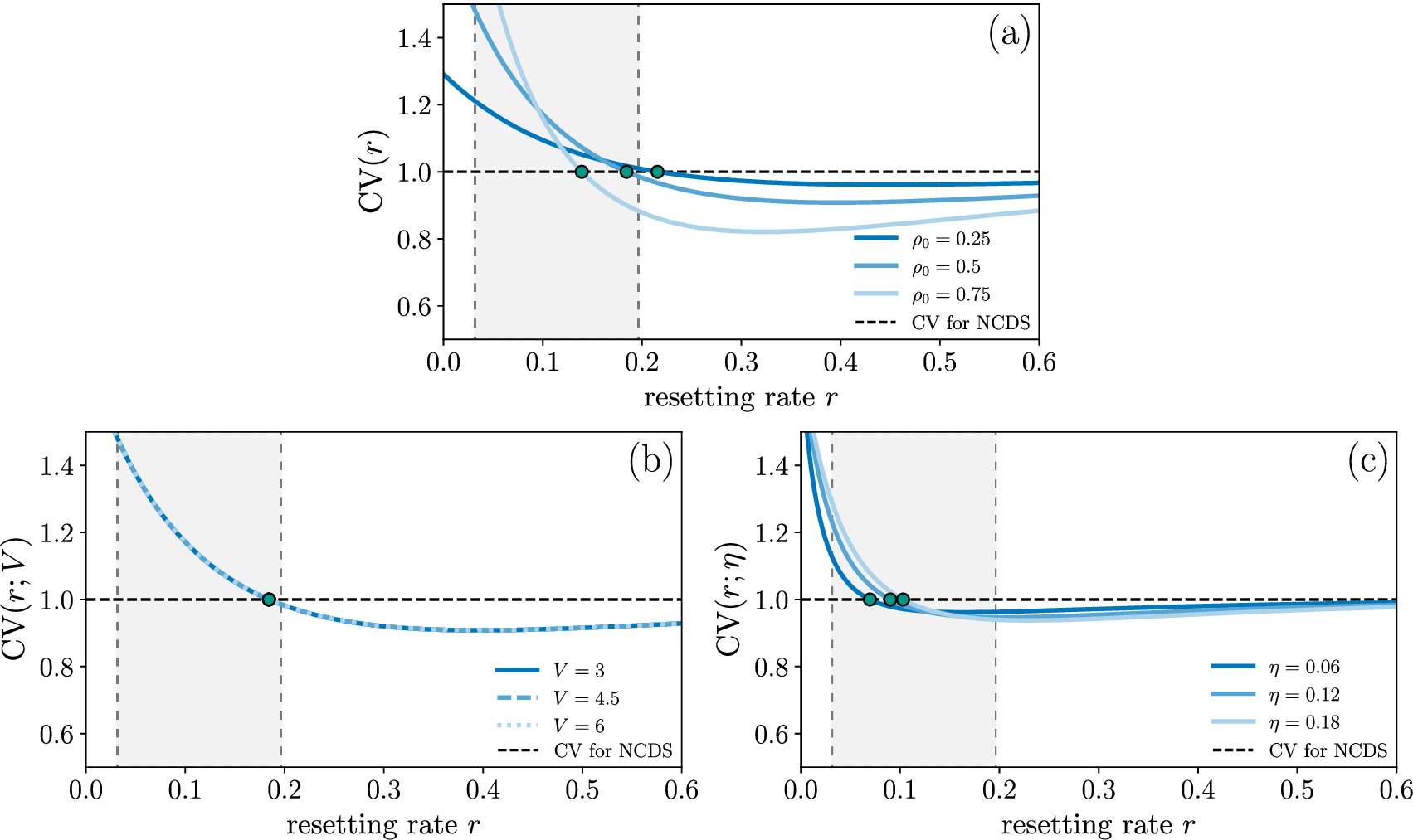}
    \caption{NCDS and SSAC coefficients of variation (a) with no resetting delays and varying $\rho_0$, (b) in the finite return velocity setting, and (c) in the finite refractory period setting. The green markers correspond to the CV evaluated at the optimal resetting rate minimizing the MFPT for each scenario. The gray shaded area represents the regime of biologically feasible parameters for cytoneme-mediated transport (see section \ref{sec:cytoneme}). In panels (b) and (c) $\rho_0$ is set to 0.5. In all panels we set $L=25$ and $v=6$}
    \label{fig13}
\end{figure}

In Fig.~\ref{fig13} we plot the CV of both NCDS and SSAC with respect to the resetting rate. We reiterate that while the NCDS CV is unity for all resetting rates and delays, the SSAC CV can depend strongly on these parameters. Unsurprisingly, the SSAC CV can be quite large for sufficiently small resetting rates, owing to the divergence of the underlying FPT without resetting. More interestingly, that the SSAC CV can be non-monotonic in $r$ reveals that for certain parameter choices, there is an optimal resetting rate which does not necessarily minimize the mean inter-arrival times but does minimize the spread in the inter-arrival time distribution. Moreover, at resetting rates that minimize the MFPT (see green dots in Fig.~\ref{fig13}), the SSAC CV is exactly one, matching that of NCDS. Beyond these resetting rates the SSAC CV dips below one before converging to it from below in the frequent resetting ($r\to\infty$) limit, suggestive of convergence to an exponential distribution. Indeed it has been proven by \cite{linn2023} that this limiting distribution is exactly exponential with rate $r\widetilde{f}(r;\eta,V)$ with $\widetilde{f}$ as in \eqref{fs2}. Altogether, it is clear from Fig.~\ref{fig13} that the CVs of NCDS and SSAC are non-negligible in the context of comparing mean inter-arrival times.

\section{Application to cytoneme-mediated transport}\label{sec:cytoneme}
Having fully developed the general theory of both the NCDS and SSAC models with resetting, we now turn to the specific example of cytoneme-mediated transport. We first summarize recent work on cytoneme dynamics by \cite{Bressloff19, Bressloff21, Othmer25}, and describe precisely how the work herein elaborates. We then detail our choice of parameters before finally using these parameters to contextualize the results of our theoretical work in cytoneme-mediated transport in the \emph{Drosophila} wing imaginal disc. In particular, we demonstrate the utility of retraction and reorientation in accelerating cargo transport between cells, and the suitability of the NCDS framework (in lieu of SSAC) to capture experimentally-measured cytoneme dynamics.

\subsection{Brief review of recent cytoneme models}\label{ap:othmer}
Numerous recent efforts have been made to develop biologically feasible mathematical models in order to characterize cytoneme-mediated transport. All of these models \citep{Bressloff19, Bressloff21, Othmer25} take cytonemes to grow and retract with constant speed; other details vary. In the work by \cite{Bressloff19} the cytoneme tip evolves as a velocity jump process in one spatial dimension, thereby alternating between motion directly towards and away from the target cell. If the cytoneme fully retracts to the source cell, a random renucleation period occurs prior to regrowth. The model by \cite{Bressloff21} builds on the work by \cite{Bressloff19} by allowing the possibility that cytonemes do not grow in the direction of a target cell. In particular, this model involves some fixed number of target cells distributed around the source cell such that the probability that the random orientation of a growing cytoneme points towards a target cell is strictly less than one. The utility of retraction is therefore immediate, as it allows the cytoneme to reorient potentially towards a target cell. In contrast to the velocity jump process with renucleation by \cite{Bressloff19}, retraction in \citep{Bressloff21} is characterized by stochastic resetting with finite return velocity and renucleation. In both of these models, morphogen is delivered by cytonemes to the target cell, where it accumulates before being processed downstream.

To our knowledge, the most recent detailed mathematical model of cytoneme-mediated transport is that of \cite{Othmer25}. The authors depart from the previous two models by focusing on `receiver-mediated transport' in which morphogen resides at the target cell and is therefore collected by cytonemes which then retract to release the morphogen at the source cell. Cytonemes independently nucleate from the source cell at a fixed rate and grow directly (in one spatial dimension) towards the target cell at a fixed velocity interspersed with random rest phases. In this model, unlike the previous models, cytoneme growth fails at some rate, and these unsuccessful excursions are removed from the system. If a cytoneme reaches the target cell before failure, it remains bound for some random time to collect morphogen before retracting at constant velocity interspersed with random rest phases. The theoretical model developed herein is therefore a natural extension of these earlier works on cytoneme-mediated transport. In particular, it combines the independent nucleation and failure implemented by \cite{Othmer25} with the reorientation mechanism of \cite{Bressloff21}.

\subsection{Parameters for cytoneme-mediated transport in the \emph{Drosophila} wing imaginal disc}\label{ap:parameters}
We justify our choice of parameters for the numerical analysis of NCDS and SSAC based on cytoneme-mediated transport in the \emph{Drosophila} wing imaginal disc. Filopodial growth velocities have been observed in the range of $(2.4$--$36)$ \unit[per-mode = symbol]{\micro\metre\per\minute} \citep{kress_filopodia_2007,huang_myoblast_2015}; we choose $v=6$ \unit[per-mode = symbol]{\micro\metre\per\minute} to match the cytoneme extension velocity used by \cite{Othmer25}. We also use the nucleation rate of \cite{Othmer25}, which is $\lambda=0.9$ \unit{\per\minute}. According to \cite{casas-tinto_cytonemes_2019}, cytonemes nucleating from \emph{Drosophila} wing imaginal disc cells have been observed to reach lengths between 2--150 \unit{\micro\metre}. More specifically, \cite{huang_myoblast_2015} observed that cytonemes contacting the disc extend as much as 25 \unit{\micro\metre}, which is roughly the length of five myoblast cell diameters. Based on this information, we set the distance between producer and target cells to be $L=25$ \unit{\micro\metre}. We set $\rho_0=0.5$ since this is an unbiased choice for the model. These parameters are summarized in Table \ref{tab:parameters}.
\begin{table}[ht!]
\caption{Parameter notation and values used for the numerical analysis of the NCDS and SSAC models}\label{tab:parameters}
\begin{tabular}{@{}llll@{}}
\toprule
Symbol & Value  & Units & Description\\
\midrule
$v$ & 6 & \unit[per-mode = symbol]{\micro\metre\per\minute} & Cytoneme extension velocity\\
$L$ & 25 & \unit{\micro\metre}  & Distance between producer and receiver cells  \\
$\lambda$ & 0.9 & \unit{\per\minute} & Cytoneme nucleation (insertion) rate\\
$\rho_0$ & 0.5 & --- & Probability of moving in the direction of the receiver cell\\
\bottomrule
\end{tabular}
\end{table}

For the parameters that remain, we specify feasible ranges rather than fixed values. Experimental data suggest that cytonemes extend for periods of several minutes ($\sim$5--30 \unit{\min}) before retracting \citep{bischoff_cytonemes_2013,barbosa_protocol_2022}, hence the retraction (resetting) rate likely belongs to the interval $(0.033$--$0.198)$ \unit{\per\minute}. A similar argument applies for the renucleation (refractory) time, so we assume it to be of the same order. Since \cite{huang_myoblast_2015} and \cite{barbosa_protocol_2022} suggest that retraction is slower than extension, we take the return velocity to be $V=\alpha v$ with $\alpha\in(0,1]$. Finally, to estimate the degradation rate we observe from the work by \cite{barbosa_protocol_2022} that cytoneme lifetimes are 8--55 \unit{\min}, yielding a degradation rate of $(0.018$--$0.12)$ \unit{\per\minute}. These estimates are summarized in Table \ref{tab:param_ranges}.
\begin{table}[ht!]
\caption{Estimated ranges for not entirely unreported parameters}\label{tab:param_ranges}
\begin{tabular}{@{}lllll@{}}
\toprule
Symbol & Estimated range  & Units & Description\\
\midrule
$r$ & (0.033--0.198) & \unit{\per\minute} & Cytoneme retraction (resetting) rate\\
$V$ & (0.001--6) & \unit[per-mode = symbol]{\micro\metre\per\minute}  & Cytoneme retraction velocity\\
$\eta^{-1}$ & (5--30) & \unit{\min} & Cytoneme mean renucleation (refractory) period\\
$\mu$ & (0.018--0.12) & \unit{\per\minute} & Cytoneme degradation rate\\
\bottomrule
\end{tabular}
\end{table}

\subsection{NCDS describes cytoneme dynamics better than SSAC}
We now interpret the results in sections \ref{sec:single-res} through \ref{sec:comparison} in the context of cytoneme-mediated transport in the \emph{Drosophila} wing imaginal disc. Although each figure in these earlier sections illustrates general theoretical results, all were produced using the parameters in Tables \ref{tab:parameters} and \ref{tab:param_ranges}. By prescribing the units in these tables to the corresponding parameters, we realize implications specifically for cytoneme dynamics.

In the remainder of this section we use terminology from the schematic illustration of cytoneme-mediated directed search with resetting in Fig.~\ref{fig1} to underscore the biological interpretation. We therefore identify the insertion rate $\lambda$ with the nucleation rate, the resetting rate $r$ with the retraction rate, and the refractory rate $\eta$ with the renucleation rate.

\paragraph{Single-cytoneme dynamics under SSAC}
Section \ref{sec:single-res} contains the general theory for a single searcher undergoing sequential rounds of directed search-and-capture with resetting. The gray shaded area in Fig.~\ref{fig5} highlights the estimated range of cytoneme retraction rates $r$ as in Table \ref{tab:param_ranges}. Notice that for $\rho_0\geq 0.5$ the optimal retraction rates which minimize the MFPT with instantaneous retraction are within this estimated range while for $\rho_0<0.5$ the optimal retraction rates overshoot. This observation would suggest that, under the SSAC framework with instantaneous retraction and renucleation, the cytoneme reorientation mechanism is in some sense not optimized to minimize target search times when target cells are sufficiently sparse. We therefore argue that such a framework does not sufficiently capture the relevant dynamics.

\begin{figure}[ht!]
    \centering
        \includegraphics[width=0.75\textwidth]{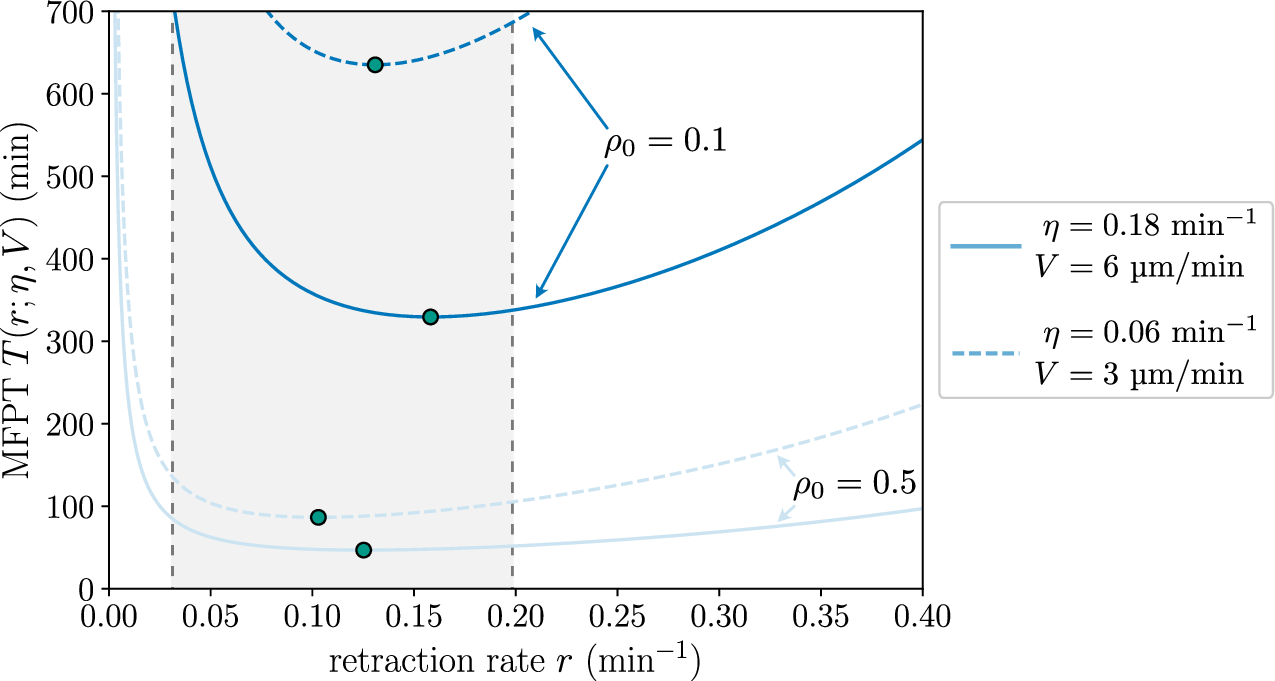}
    \caption{SSAC MFPT for directed search with finite return velocity $V$ and refractory periods $\eta^{-1}$ as a function of the retraction rate $r$. Green markers denote the optimal retraction rates that minimize the MFPT. The gray shaded area represents the regime of biologically feasible parameters for cytoneme-mediated transport. We set $L=25$ \unit{\micro\metre} and $v=6$ \unit[per-mode = symbol]{\micro\metre\per\minute}}
    \label{fig14}
\end{figure}

Turning to SSAC with non-instantaneous retraction and renucleation (see Fig.~\ref{fig7}), we make the following insights: Since finite return velocities do not alter the optimal retraction rate (Fig.~\ref{fig7}a), they also do not affect the range of $\rho_0$ over which optimal retraction is biologically feasible. Finite renucleation times, on the other hand, decrease $r^*$ (Fig.~\ref{fig7}b) and therefore increase the range of $\rho_0$ over which the optimal retraction rate is within biological range. In Fig.~\ref{fig14} we explore the effects of both sources of delays on the optimal retraction rate. It can be seen that when renucleation periods and finite retraction velocities are incorporated, the optimal retraction rates for $\rho_0<0.5$ are within biological range (see gray shaded area in Fig.~\ref{fig14}). One might then conjecture that, even in environments sparse with target cells, cytonemes minimize their average search time via na\"ive retraction and reorientation without necessarily obtaining information about their environment.

\paragraph{Cytoneme population dynamics under NCDS}
Indeed non-instantaneous retraction and renucleation yield optimal retraction rates within biological range for the SSAC model of cytoneme-mediated transport in a sparse target cell environment. However, it is clear from biological data that multiple cytonemes can and do grow in tandem and moreover fail altogether to contact target cells \citep{bischoff_cytonemes_2013,huang_myoblast_2015,du_gpi-anchored_2022}. We therefore pivot to NCDS, whose general theory is contained in section \ref{sec:non-conservative}.

Unsurprisingly, at the population level, where cytonemes are independently nucleated and degraded, the retraction rate that maximizes flux into the target cell differs from that which minimizes the MFPT in the single-cytoneme SSAC setting. Assuming for now that retraction and renucleation is instantaneous, we make the following observations: Substituting the parameters in Table \ref{tab:parameters} into \eqref{rstar} yields an optimal SSAC retraction rate of $r^*=0.18$ \unit{\per\minute}, hence from \eqref{eq:mu_crit} $\mu_\textup{crit}=0.18$ \unit{\per\minute}. We therefore have from Table \ref{tab:param_ranges} that cytoneme degradation rates $\mu=\mu_\textup{crit}-\nu$ with $\nu\in(0.06,0.162)$ \unit{\per\minute} are within biological range. These values of $\mu$ correspond to non-monotonic curves in Fig.~\ref{fig8}, indicative of the existence of retraction rates $r$ which maximize flux into target cells. An important observation is that the optimal retraction rate $r^*_\mu$ as in \eqref{rmustar} now depends on the degradation rate $\mu$. 

Relaxing our assumptions on retraction and renucleation to be non-instantaneous, Figs.~\ref{fig9}c and~\ref{fig9}d illustrate the existence of optimal retraction rates for a subspace of the biologically feasible parameters in Table~\ref{tab:param_ranges}. These figures show that for faster retraction velocities and renucleation rates, the range of degradation rates that still allow the existence of an optimal retraction rate increases. In any case, to obtain further conjectures on the mechanisms of cytoneme-mediated transport at the population level from the NCDS model with resetting, one must contrast specific experimental data with Figs.~\ref{fig9}c and~\ref{fig9}d. That is, if the experimental data is within the subspace allowing the existence of optimal retraction rates, the model would suggest that producer cells maximize their cytoneme-mediated delivery of resources to target cells via na\"ive retraction and reorientation only by collecting information about the degradation rate from their environment.

\paragraph{Comparing the efficiency of NCDS and SSAC as cytoneme-mediated transport models}
Now we directly compare the efficiency of cytoneme-mediated transport when modeled as NCDS versus SSAC using the general results of section~\ref{sec:comparison}. We begin by analyzing the effects of renucleation periods and finite retraction velocity on the mean behavior of each model. Figures \ref{fig11}a and \ref{fig12}a show the maximum ratio of the mean inter-arrival times of NCDS and SSAC. At the theoretical level, these figures reveal fundamentally different effects from each type of retraction delay as detailed in section~\ref{sec:comparison}. However, as indicated by the gray bands in Figs.~\ref{fig11}b and \ref{fig12}b, the feasible retraction rates for cytoneme-mediated transport (see Table \ref{tab:param_ranges}) correspond to NCDS outpacing SSAC. That is, for biologically-typical parameters in the \emph{Drosophila} wing imaginal disc, mean inter-arrival times of NCDS are faster than those of SSAC. We also note the robustness of NCDS over SSAC with finite refractory periods. In particular, we can see that the gray dashed box in Fig.~\ref{fig11}a, which contains the biologically-feasible parameter space of $(\eta,\mu)$, is almost entirely below the $R(\infty,\eta)$ phase separatrix, below which NCDS outpaces SSAC regardless of the retraction rate.

In Fig.~\ref{fig13} we compare the two models beyond mean inter-arrival times. We infer from the gray band in Fig.~\ref{fig13} that within the biologically feasible range of retraction rates for cytoneme-mediated transport, the CV of SSAC almost always exceeds that of NCDS, which is unity. Only in the limit of instantaneous retraction and renucleation with $\rho_0>0.5$ (see Fig.~\ref{fig13}a) does SSAC have a notably smaller CV. A final curious observation to make here is that, under any retraction mechanism in SSAC, the optimal retraction rate to minimize mean inter-arrival times yields a unit CV--the same as in NCDS (see green markers in Fig.~\ref{fig13}). NCDS therefore not only outpaces SSAC at the level of mean target cell inter-arrival times, it also achieves an inter-arrival time spread that SSAC can at most match, and does so with a CV that is exactly one, independent of the retraction rate and corresponding delays.

\subsection{NCDS validates and predicts experimental data}
To finalize the interpretation of our theoretical work in the context of cytoneme-mediated transport, we systematically explore several observables from the NCDS model, fixing the values in Table \ref{tab:parameters} and allowing the full range of parameters in Table \ref{tab:param_ranges}. We first compute the stationary mean number of cytonemes $N^*$ given in \eqref{Ndelays}. The NCDS model predicts $N^*\in[5.4,39.5]$, which contains the experimental average of 17 cytonemes per cell in steady state \citep{bischoff_cytonemes_2013}. We do the same for the mean cytoneme lifetime, computed as $\mu^{-1}(1-\widetilde{f}(\mu;\eta,V))$, with $\widetilde{f}(s;\eta,V)$ given in \eqref{fs2}. The NCDS model predicts a mean cytoneme lifetime within (5.98--43.87) minutes, spanning the experimentally measured distribution of $25.07 \pm 11.3$ minutes \citep{huang_myoblast_2015}. These agreements between our NCDS model and experimental data provide a reassuring consistency check: the ranges for the retraction rate $r$, mean renucleation period $\eta^{-1}$, and degradation rate $\mu$ used herein, though not individually reported in the literature, combine to produce the correct order of magnitude for various lifetime statistics.

Finally, we compute the flux of resources into a target cell $J_L$ given by \eqref{ss_delays} and the mean inter-arrival time $J_L^{-1}$. To our knowledge, no direct measurements of delivery rate or inter-arrival times between successive producer-target contacts have been reported in the literature. We therefore use our model to predict these measurables. Using the full range of parameters in Table \ref{tab:param_ranges}, the NCDS model predicts (0.12--0.53) deliveries per minute, hence the range of mean inter-arrival times is predicted to be $J_L^{-1}\in(1.88,8.09)$ minutes. All of these results are summarized in Table \ref{tab:model_results}.

\begin{table}[ht!]
\caption{Numerical results from the NCDS model fitted with parameter values from Tables \ref{tab:parameters} and \ref{tab:param_ranges}}\label{tab:model_results}
\begin{tabular}{@{}lll@{}}
\toprule
Description & Computed range  & Units\\
\midrule
Number of cytonemes per producer cell & (5.38--39.48) & ---\\
Mean lifetime of a single cytoneme & (5.98--43.87) & \unit{\minute}\\
Flux of resources into a receiver cell & (0.12--0.53) & \text{deliveries}/\unit{\minute}\\
Mean inter-arrival time & (1.88--8.09) & \unit{\minute}\\
\bottomrule
\end{tabular}
\end{table}

\section{Discussion}\label{sec:discussion}
In this paper we formulated cytoneme-mediated and motor-driven cellular transport processes in terms of non-conservative directed search (NCDS) with stochastic resetting. This allowed us to exploit a general property of non-conservative search processes recently obtained by \cite{Giral26b}: in the large-time limit the target arrival statistics are given by a homogeneous Poisson process whose rate is the stationary flux into the target. We focused herein on the example of ballistic transport along a pair of branches radiating from a common node, with a target located at the distal end of one branch and the other branch taken to be semi-infinite. Particles are inserted into the node at rate $\lambda$, degraded at rate $\mu$, and reset to the common node at rate $r$. We calculated the stationary target arrival statistics using the FPT density of single-particle search and compared our results with a sequential search-and-capture (SSAC) process.

We identified two major differences between NCDS and SSAC. First, the mean NCDS inter-arrival times remain finite as $r\rightarrow 0$ even though those of SSAC blow up. We further established parameter regimes in which NCDS outpaces SSAC at the level of the mean. Second, the distribution of inter-arrival times is exponential in the former case ($\mbox{CV}^{\mathrm{NC}}=1$) and non-exponential in the latter ($\mbox{CV}^{\mathrm{C}}\neq 1$). Altogether these results highlight the existence of substantial differences in target search times between conservative and non-conservative settings with stochastic resetting.

Finally, we applied the NCDS model to cytoneme-mediated transport in the \emph{Drosophila} wing imaginal disc. Using parameter values specific to this biological example, we found not only that NCDS outperforms SSAC as a transport model but in particular that the NCDS model shows remarkable agreement with available experimental data. We therefore believe our analysis sheds rigorous light on both the utility of cytoneme retraction in accelerating transport and how this new model for transport can be used to predict unreported values.

\begin{figure}[ht!]
    \centering
        \includegraphics[width=8cm]{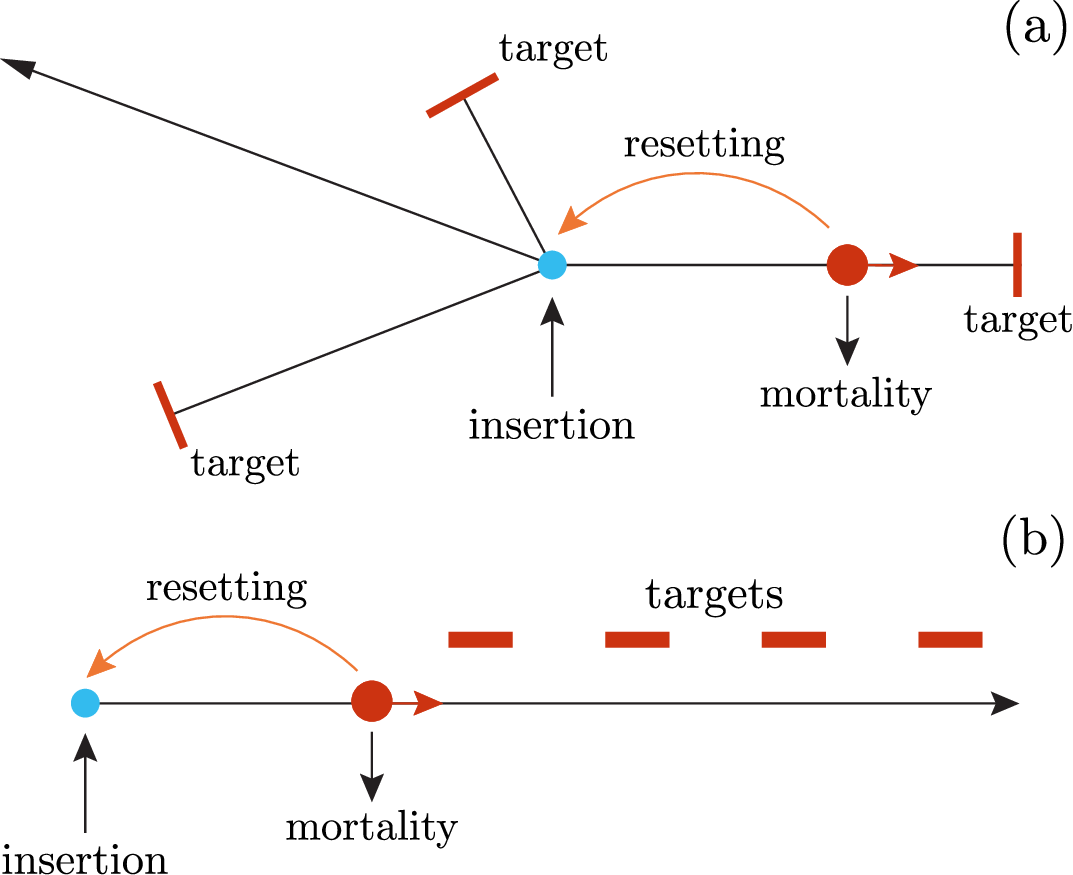}
    \caption{Some alternative search domains to Fig.~\ref{fig3} (for simplicity only a single particle is shown). (a) Domain with several target-containing branches at distinct lengths from the common node. (b) Single semi-infinite branch with an array of targets distributed along its length}
    \label{fig15}
\end{figure}

There are at least two distinct directions for future work. First, one could consider NCDS for more complicated search domains; two examples are illustrated in Fig.~\ref{fig15}. Figure \ref{fig15}a is a natural generalization of Fig.~\ref{fig3}, consisting of several finite branches of different lengths, each of which has a target at its terminus. The insertion rate into the $j$th branch is now $\lambda \rho_j$ with $\sum_j\rho_j=1$. The analysis of section \ref{sec:non-conservative} can be extended to the multi-target case. For example, using queueing theory and the thinning property of a Poisson process, it can be shown that in the large-time limit, the arrival statistics at the $j$th target is given by a homogeneous Poisson process whose rate is equal to the stationary flux into the given target. Figure \ref{fig15}b shows a search domain previously considered by \cite{Bressloff20} which consists of a partially-absorbing semi-infinite line where targets are identified with disjoint subintervals within which a particle can be absorbed at some rate $\kappa$. For example, if $p(x,t)$ is the probability density for a particle to be located at $x\in [0,\infty)$ and the $j$th target occupies the interval $[a_j,b_j]$, then the $j$th target flux is $\kappa \int_{a_j}^{b_j} p(x,t)\,\d x$.

The second direction would involve feeding the target-arrival statistics analyzed in this paper into a queueing model of target resource accumulation along analogous lines to previous work on SSAC by \cite{Bressloff20,Bressloff21}. Assuming that the build-up of resources is counterbalanced by degradation, there will exist a stationary number of resources in the long-time limit. One way to calculate the statistics of resource accumulation under SSAC is to formulate multiple search-and-capture events in terms of a $G/M/\infty$ queue, as originally shown for a cytoneme-mediated search process without resetting by \cite{Bressloff19}. That is, the target is treated as an infinite-server queue, the delivery of a resource signifies the arrival of a customer, and degradation or utilization of a resource corresponds to a customer being serviced. The theory of $G/M/\infty$ queues has also been used to analyze target resource accumulation in diffusive search-and-capture processes by \cite{Bressloff20b}, and has been generalized to the case of a finite number of servers, $c$, by considering $G/M/c$ queues by \cite{Giral25,Giral26a}. One major difference from the infinite-server queue is that the number of resources can blow up if the mean arrival rate exceeds the mean service rate. A major implication of this paper and the recent work by \cite{Giral26b} is that the accumulation of resources within a target under non-conservative search can be analyzed in terms of an $M/M/c$ rather than a $G/M/c$ queue (where $c$ may be finite or infinite).

\backmatter

\bookmarksetup{startatroot}
\bmhead{Acknowledgements}
J.G.B.~was supported by a Roth PhD scholarship funded by the Department of Mathematics at Imperial College London.

\bookmarksetup{startatroot}
\bmhead{Data Availability}
This manuscript has no associated experimental data. The code used to generate the figures and the numerical results is available from the corresponding author upon request.



\end{document}